\documentclass[11pt]{amsart}

\usepackage[utf8]{inputenc}
\usepackage[T1]{fontenc}
\usepackage{lmodern}
\usepackage{amsmath,amssymb,amsthm,mathtools}
\usepackage[inline]{enumitem}
\usepackage{booktabs}
\usepackage{array}
\usepackage{listings}
\usepackage{microtype}
\usepackage[letterpaper,margin=1in]{geometry}
\usepackage[hidelinks]{hyperref}
\hypersetup{pdftitle={Uniqueness of complete sets of mutually unbiased bases in dimension seven}}

\numberwithin{equation}{section}
\theoremstyle{plain}
\newtheorem{theorem}{Theorem}[section]
\newtheorem{proposition}[theorem]{Proposition}
\newtheorem{lemma}[theorem]{Lemma}
\newtheorem{corollary}[theorem]{Corollary}
\newtheorem*{maintheorem}{Main Theorem}
\newtheorem*{theoremP}{Theorem P}
\theoremstyle{definition}
\newtheorem{definition}[theorem]{Definition}

\theoremstyle{remark}
\newtheorem{remark}[theorem]{Remark}

\newcommand{\C}{\mathbb{C}}
\newcommand{\Cp}{\mathbb{C}_7}
\newcommand{\Q}{\mathbb{Q}}
\newcommand{\Z}{\mathbb{Z}}
\newcommand{\F}{\mathbb{F}_7}
\newcommand{\Oc}{\mathcal{O}}
\newcommand{\mm}{\mathfrak{m}}
\newcommand{\kk}{\Bbbk}
\newcommand{\one}{\mathbf{1}}
\newcommand{\T}{\mathsf{T}}
\newcommand{\ac}{\operatorname{ac}}
\newcommand{\red}[1]{\widetilde{#1}}
\newcommand{\rank}{\operatorname{rank}}
\newcommand{\supp}{\operatorname{supp}}
\newcommand{\diag}{\operatorname{diag}}
\newcommand{\spn}{\operatorname{span}}
\newcommand{\Lean}[1]{\texttt{#1}}
\newcommand{\inv}{^{-}}

\providecommand{\doi}[1]{\href{https://doi.org/#1}{\nolinkurl{doi:#1}}}
\providecommand{\arxiv}[1]{\href{https://arxiv.org/abs/#1}{\nolinkurl{arXiv:#1}}}

\lstdefinelanguage{lean}{
  morekeywords={def,theorem,lemma,structure,where,noncomputable,abbrev,fun,Prop,
    Type,by,with,match,if,then,else,let,have,show,from,namespace,end,open,
    import,private,variable,instance},
  sensitive=true,
  morecomment=[l]{--},
  morestring=[b]",
}
\begin{document}

\title[Uniqueness of complete MUBs in dimension seven]{Uniqueness of complete sets of
mutually unbiased bases in dimension seven}

\author[J.~Yang]{Jinze Yang}
\address{School of Physics, Xidian University, Xi'an 710071, China}

\author[Y.~Liu]{Yile Liu}
\address{School of Mathematical Sciences, Peking University, Beijing 100871, China}

\author[Y.~Li]{Yangyang Li}
\address{Key Laboratory of Intelligent Perception and Image Understanding of Ministry of
Education of China, Collaborative Innovation Center of Quantum Information of Shaanxi
Province, Institute of Interdisciplinary Quantum Science and Technology (IIQST), School of
Artificial Intelligence, Xidian University, Xi'an 710071, China}
\email{yyli@xidian.edu.cn}

\author[X.-H.~Deng]{Xiu-Hao Deng}
\address{Shenzhen International Quantum Academy, Shenzhen 518048, China}
\address{Shenzhen Branch, Hefei National Laboratory, Shenzhen 518048, China}
\email{dengxiuhao@iqasz.cn}

\thanks{Corresponding authors: Yangyang Li (\href{mailto:yyli@xidian.edu.cn}{yyli@xidian.edu.cn})
and Xiu-Hao Deng (\href{mailto:dengxiuhao@iqasz.cn}{dengxiuhao@iqasz.cn}).}

\date{December 2026}

\subjclass[2020]{Primary 15B34; Secondary 05B20, 81P15, 68V20}
\keywords{Mutually unbiased bases, complex Hadamard matrices, Petrescu matrices,
$p$-adic valuation, formal verification, Lean}

\begin{abstract}
Every complete set of eight mutually unbiased bases in $\C^7$ is equivalent
to the computational basis together with the seven quadratic bases.
Equivalently, up to a common unitary and phases, the $56$ basis vectors of
every complete set in $\C^7$ are the stabilizer states of a seven-level
system. Uniqueness was known in dimensions two to five, where it rests on the
classification of complex Hadamard matrices; in dimension seven no such
classification is available, and Petrescu's one-parameter family already
gives inequivalent pairs of bases. We study the $7$-adic valuations and
residues of the cross-ratios of the $28$ transition matrices. A transition
matrix with a non-unit cross-ratio is a Petrescu matrix, and we show that in
a non-standard set four of the bases would be pairwise related by Petrescu
matrices, a configuration that we rule out. Along the way we give a short
proof, using only linear algebra and Chebotarev's theorem, that there are at
most $\binom{2p-2}{p-1}$ cyclic $p$-roots for every prime $p$. The proof of the main theorem is formalized
in Lean~4 with Mathlib.
\end{abstract}

\maketitle

\section{Introduction}\label{sec:intro}

Two orthonormal bases $\{e_i\}$ and $\{f_j\}$ of $\C^d$ are \emph{mutually
unbiased} if $|\langle e_i,f_j\rangle|^2=1/d$ for all $i,j$. At most $d+1$
bases can be pairwise unbiased. A family attaining this bound is a
\emph{complete set} of mutually unbiased bases (MUBs). Ivanovi\'c~\cite{Ivanovic1981}
and Wootters and Fields~\cite{WoottersFields1989} introduced such sets for
optimal quantum state determination. They exist in every prime-power dimension.
For an odd prime $p$ the standard set consists of the computational basis and
\begin{equation}\label{eq:standard}
  \mathcal B_a=\Bigl\{\,p^{-1/2}\bigl(\zeta^{a x^2+j x}\bigr)_{x\in\mathbb F_p}
  \;:\; j\in\mathbb F_p\Bigr\},\qquad a\in\mathbb F_p,\quad \zeta=e^{2\pi i/p}.
\end{equation}
Two sets are \emph{equivalent} if they differ by a common unitary map,
permutations of the bases and of the vectors within each basis, and
individual vector phases.

The survey~\cite{DEBZ2010} asks whether complete sets in each prime
dimension are unique up to equivalence.
Brierley, Weigert and Bengtsson~\cite{BWB2010} proved uniqueness in dimensions
$2$ through $5$. In dimension $5$, Haagerup's classification~\cite{Haagerup1997}
makes every complex Hadamard matrix equivalent to the Fourier matrix.
In dimension $7$ no such classification is available. Petrescu's
one-parameter family of inequivalent Hadamard matrices~\cite{Petrescu1997}
already gives inequivalent pairs of bases; see~\cite{ZK2019} for an
algebraic description of these pairs and~\cite{BN2026} for the subfactors
defined by Petrescu's matrices. Dimension $6$, the smallest dimension that is
not a prime power, was settled only recently. The complex Hadamard matrices
of order $6$ have been classified~\cite{CWT2026a}, and several
computer-assisted proofs, some of them conditional on the correctness of
floating-point arithmetic, show that at most three bases of $\C^6$ are
pairwise unbiased~\cite{CWT2026b,Jaswal2026a,Jaswal2026b,OAIMUB}. That $\C^6$
admits no complete set also follows from certificates checked in exact
integer and rational arithmetic~\cite{OAIFourier,YLLD2026}. For the earlier
history of dimension $6$ see~\cite{BBELTZ2007,MW2026}.

\begin{maintheorem}
Every complete set of eight mutually unbiased bases of $\C^7$ is equivalent to
the standard set, i.e.\ the computational basis together with the seven bases
$\mathcal B_a$, $a\in\F$, of~\eqref{eq:standard}.
\end{maintheorem}

In quantum-information terms, let $Xe_x=e_{x+1}$ and $Ze_x=\zeta^xe_x$
($x\in\mathbb F_p$) be the shift and clock operators on $\C^p$, where $(e_x)$
is the computational basis, an eigenbasis of $Z$. A direct computation shows
that $\mathcal B_a$ is an eigenbasis of $XZ^{2a}$, so the standard set is
the Weyl--Heisenberg construction and its $p(p+1)$ vectors are the stabilizer
states of a single $p$-level system~\cite{DEBZ2010}. The Main Theorem
therefore says that, after one unitary change of frame, the $56$ vectors of
any complete set in $\C^7$ are the stabilizer states up to phases. Every
measurement scheme built from a complete set in dimension $7$, such as
optimal state determination~\cite{WoottersFields1989} and the other
applications surveyed in~\cite{DEBZ2010,MW2026}, is thus unitarily equivalent
to the stabilizer one; in particular, the symmetry group of every complete set
in $\C^7$ contains a conjugate of the Clifford group.

\subsection*{Method}
Our approach is arithmetic. For bases $B_k,B_l$ we normalize $\sqrt7\,B_k^*B_l$
to a dephased complex Hadamard matrix $H$, whose entries are cross-ratios of
the two bases, and we study these cross-ratios through a $7$-adic valuation
$v$ on $\C$ obtained from a field isomorphism $\C\cong\Cp$
(Section~\ref{sec:prelim}). The isomorphism respects neither complex
conjugation nor the topology, but unimodularity enters only through the
identity $\overline z=1/z$ for $|z|=1$. So the orthogonality relations become
Laurent polynomial identities with rational coefficients, which can be
reduced modulo the maximal ideal of $v$ and analysed layer by layer in the
valuation. In the standard set every such $H$ is, up to permutations of rows
and columns, the Fourier matrix $(e^{2\pi ijk/7})_{j,k}$ (a Gauss sum
computation), so all cross-ratios are units congruent to $1$ modulo the prime
above $7$, with $v(H_{jk}-1)\in\{1,\infty\}$. We classify the pairs of bases
of an arbitrary complete set by the reduction of $H$ and show that every
deviation from this picture leads to a contradiction.

\subsection*{Outline}
An edge of the complete graph $K_8$ on the eight bases is labelled $P$ if
some entry of $H$ is a non-unit, $D$ if all entries are units and $H$ reduces
to the all-ones matrix $J$, and $U$ otherwise (Section~\ref{sec:skeleton}).
\begin{itemize}
\item $P$-edges are exactly the Petrescu transitions $H_r(u)$ with $v(u)>0$
  (Theorem~P, Section~\ref{sec:P}).
\item In a non-standard set every $D$-edge is \emph{deep}, i.e.\
  $H\equiv J\pmod{\sqrt{-7}}$, and deep edges form cliques of size at most
  three (Section~\ref{sec:D}). This uses a self-contained count of the $924$
  cyclic $7$-roots.
\item There is no triangle of $U$-edges (Section~\ref{sec:U}).
\item The triangles $PPU$, $DPU$, $PPD$ and transitive triangles of suitably
  oriented $P$-edges are impossible (Section~\ref{sec:mixed}).
\end{itemize}
A short graph argument (Section~\ref{sec:skeleton}) then shows that four
bases would be pairwise $P$-adjacent, and every orientation of their six
edges contains a transitive triangle. Section~\ref{sec:remarks} discusses
which steps depend on the dimension, and Section~\ref{sec:formal} describes
the Lean~4 formalization. For the longest case analyses we give the structure
and the key identities here; their complete proofs are in the supplementary
material, which also contains a guide to the Lean sources. The supplementary
material is available as an ancillary file of the arXiv version of this paper
and in the repository of the formalization~\cite{Zenodo}.

As a by-product, the argument of Section~\ref{sec:D} gives a short proof, by
linear algebra and Chebotarev's theorem, that for every prime $p$ there are at
most $\binom{2p-2}{p-1}$ cyclic $p$-roots (Remark~\ref{rem:haagerup}). Haagerup
\cite{Haagerup2008} proved that this is their number counted
with multiplicity, using Chebotarev's theorem and the multiplicity theory of
proper holomorphic maps.

\section{Preliminaries}\label{sec:prelim}

Indices of vectors and of $7\times7$ matrices run over $\F=\Z/7\Z$. We write
$J$ for an all-ones matrix, $\one$ for the all-ones vector, $e_S$ for the
indicator vector of $S$, $X^\T$ and $X^*$ for the transpose and the conjugate
transpose, $X\circ Y$ for the entrywise product and, if $X$ has nonzero
entries, $X\inv$ for the \emph{entrywise} inverse; the matrix inverse is
$X^{-1}$. A complete set of MUBs in $\C^7$ is a family $S=(B_0,\dots,B_7)$ of
unitary matrices, the columns of $B_k$ being the $k$-th basis, with
$|(B_k^*B_l)_{ij}|^2=1/7$ for all $k\ne l$ and $i,j$. It is \emph{standard} if
it is equivalent to $(I,\mathcal B_0,\dots,\mathcal B_6)$.

\subsection{Dephased Hadamard matrices}

\begin{definition}\label{def:DCH}
A \emph{dephased complex Hadamard matrix} (DCH) is an $H\in\C^{7\times 7}$
with $|H_{ij}|=1$, $H_{0j}=H_{i0}=1$ and $H(H\inv)^\T=(H\inv)^\T H=7I$, i.e.\
$\sum_{j}H_{ij}/H_{i'j}=7\delta_{ii'}$ and $\sum_i H_{ij}/H_{ij'}=7\delta_{jj'}$.
As $H\inv=\overline H$, the last condition is $HH^*=7I$.
\end{definition}

The definition is invariant under transposition, under permutations of rows
and columns fixing the index $0$, and under $H\mapsto (H\inv)^\T$.

\begin{lemma}\label{lem:cross}
Let $S$ be a complete set, $k\ne l$, $M=B_k^*B_l$ and
$H^{kl}_{ij}=M_{ij}M_{00}/(M_{i0}M_{0j})$. Then $H^{kl}$ is a DCH,
$\sqrt7\,M=D_1H^{kl}D_2$ for unimodular diagonal $D_1,D_2$, and
\textup{(a)} $H^{lk}_{ij}=1/H^{kl}_{ji}$; \textup{(b)} choosing row $a$ and
column $b$ as reference gives the DCH $H_{ij}H_{ab}/(H_{ib}H_{aj})$, and the
cross-ratios $H_{ij}H_{i'j'}/(H_{ij'}H_{i'j})$ are invariant under rephasing
the basis vectors.
\end{lemma}

\begin{proof}
As $1/M_{ij}=7\overline{M_{ij}}$ and $M$ is unitary,
$\sum_jH_{ij}/H_{i'j}=(M_{i'0}/M_{i0})\sum_jM_{ij}/M_{i'j}
=(M_{i'0}/M_{i0})\,7(MM^*)_{ii'}=7\delta_{ii'}$; columns are similar. (a)
follows from $B_l^*B_k=M^*$ and $1/\overline z=z$ for $|z|=1$, and (b) is a
direct computation.
\end{proof}

\begin{lemma}[triangle relation]\label{lem:triangle-gram}
Let $A,B,C$ be pairwise unbiased bases, $g=i\sqrt7$ and $U_{AB}=g\,A^*B$. Then
$U_{AB}U_{BC}=g\,U_{AC}$ and $U_{BA}=-(U_{AB}\inv)^\T$, and the triangle
products $T_{ijk}=U_{AB}(i,j)U_{BC}(j,k)U_{CA}(k,i)$ satisfy
$\sum_i T_{ijk}=\sum_jT_{ijk}=\sum_kT_{ijk}=-g$ (summing over one index). The
reversed products $-1/T_{ijk}$ satisfy the same identities.
\end{lemma}

\begin{proof}
$U_{AB}U_{BC}=g^2A^*BB^*C=g\,U_{AC}$. For $z=(A^*B)_{ji}$ we have
$\overline z=1/(7z)$, hence $g\overline z=-1/(gz)$, i.e.\
$U_{BA}(i,j)=-1/U_{AB}(j,i)$. So
$\sum_kU_{BC}(j,k)U_{CA}(k,i)=g\,U_{BA}(j,i)=-g/U_{AB}(i,j)$, i.e.\
$\sum_kT_{ijk}=-g$; the other sums follow by cyclic symmetry.
\end{proof}

\subsection{The \texorpdfstring{$7$}{7}-adic valuation}

Let $\Cp$ be the completion of an algebraic closure of $\Q_7$. Both $\C$ and
$\Cp$ are algebraically closed of characteristic $0$ and have the cardinality
of the continuum, so by Steinitz's theorem there is a field isomorphism
$\iota\colon\C\to\Cp$, which we fix. Put $v(x)=-6\log_7|\iota(x)|_7\in\Q$ for
$x\ne0$ and $v(0)=+\infty$, so $v(7)=6$ and $v(g)=3$ for $g=i\sqrt7$. Let
$\Oc=\{v\ge0\}$, $\mm=\{v>0\}$ and $\kk=\Oc/\mm$, an algebraically closed field
of characteristic $7$; the value group is $\Q$. For $x\in\Oc$ (a matrix $X$
over $\Oc$) $\red x$ ($\red X$) is the (entrywise) residue. The map $\iota$ is
not continuous and $v(\overline z)$ need not equal $v(z)$: we apply $v$ only
to polynomial identities with rational coefficients, such as $\overline z=1/z$
for $|z|=1$, and statements about complex absolute values (for instance
Lemma~\ref{lem:char3}) are proved in $\C$.

\begin{lemma}[angular component]\label{lem:ac}
There is a homomorphism $\ac\colon\C^\times\to\kk^\times$ with
$\ac(x)=\red x$ whenever $v(x)=0$.
\end{lemma}

\begin{proof}
$\kk^\times$ is divisible, hence an injective $\Z$-module, so the residue map
$\Oc^\times\to\kk^\times$ extends to $\C^\times$.
\end{proof}

We call $\ac(x)$ the \emph{leading coefficient} of $x$ (there is no
uniformizer in $\Cp$). If $v(x)=v(y)$, then $\ac(x)/\ac(y)=\red{(x/y)}$.

\begin{lemma}[lowest layer]\label{lem:lowest}
Let $x_1,\dots,x_n\in\C^\times$, $\mu=\min_jv(x_j)$ and
$S=\{j:v(x_j)=\mu\}$. If $\sum_{j\in S}\ac(x_j)\ne0$, then
$v(\sum_jx_j)=\mu$ and $\ac(\sum_jx_j)=\sum_{j\in S}\ac(x_j)$; otherwise
$v(\sum_jx_j)>\mu$. In particular, if $\sum_jx_j=0$ then $|S|\ge2$, and if
$|S|=2$ the two leading coefficients are opposite.
\end{lemma}

\begin{proof}
For $v(c)=\mu$, $\sum_jx_j/c$ is integral with residue
$\ac(c)^{-1}\sum_{j\in S}\ac(x_j)$.
\end{proof}

Typically a sum is known to vanish or to have large valuation, and then the
leading coefficients on the \emph{lowest layer} $S$ cancel; for entrywise
inverses one obtains the \emph{highest layer}.

\begin{lemma}\label{lem:reshad}
If $H$ is a DCH with unit entries and $M=\red H$, then $M$ has nonzero entries,
$M_{0j}=M_{i0}=1$ and $M(M\inv)^\T=(M\inv)^\T M=0$.
\end{lemma}

\begin{proof}
Reduce $H(H\inv)^\T=7I$ modulo $\mm$.
\end{proof}

Such a matrix (over a field of characteristic $7$) is a \emph{residual
Hadamard matrix}; if it has rank one, it is $J$.

\subsection{Petrescu matrices}

Let $r\in\C$ be a primitive cube root of unity and $|u|=1$. Put
\[
  h=\begin{pmatrix}r\\ r^2\\ 1\end{pmatrix},\quad
  M=\begin{pmatrix}-1&r&1\\ r&-r&r^2\\ 1&r^2&-r^2\end{pmatrix},\quad
  E=\begin{pmatrix}1&-1\\-1&1\end{pmatrix},\quad
  N=\begin{pmatrix}r^2&r\\ r&r^2\end{pmatrix},
\]
and, with respect to the index blocks $G=\{0,1,2\}$, $A=\{3,4\}$, $D=\{5,6\}$,
\begin{equation}\label{eq:petrescu}
  H_r(u)=\begin{pmatrix}
    M & h\one^\T & J\\
    \one h^\T & uE & N\\
    J & N & u^{-1}E
  \end{pmatrix}.
\end{equation}
Up to permutations and unimodular diagonal factors this is Petrescu's
one-parameter family~\cite{Petrescu1997} (see also~\cite{TZ2006}). Let
$\gamma=1+3r$, so $|\gamma|^2=7$.

\begin{lemma}\label{lem:petrescu-basic}
\begin{enumerate*}[label=(\alph*)]
\item $H_r(u)H_r(u)^*=7I$.
\item $M_{ij}=\bigl(h_i+h_j+\gamma/(h_ih_j)\bigr)/3$, $M\one=h$, $Mh\inv=\one$,
  $Mh=\gamma h\inv$ and $\det M=\gamma$.
\item $H_r(u)\inv=H_{r^2}(u^{-1})$.
\item Let $\rho=\red r\in\{2,4\}\subset\F$. If $\rho=4$, then
  $\det\red M=\red\gamma\ne 0$, $\red h=(4,2,1)^\T$ and
  $3(\red M\inv)_{ij}=h_i^{-1}+h_j^{-1}$; if $\rho=2$, then $\rank\red M=2$.
\item Up to row potentials the valuation table of $H_r(u)$ is $v(u)\sigma$
  with $\sigma=e_Ae_A^\T-e_De_D^\T$.
\end{enumerate*}
\end{lemma}

\begin{proof}
All items are finite computations. For (a) use $M\one=h$, $Mh\inv=\one$,
$MM^*=I+2yx^\T$ with $x=(1,r,r^2)^\T$, $y=\overline x$, and $N\one=-\one$,
$EN^*=-NE$, $NN^*=(J+3E)/2$; each diagonal $2\times2$ block of
$H_r(u)H_r(u)^*$ is $3J+2E+(J+3E)/2=7I_2$ and the off-diagonal blocks vanish.
(c) holds as the entries are roots of unity or $\pm u^{\pm1}$ and
$\overline r=r^2$. For (d), $1+3\cdot4\equiv6$ and $1+3\cdot2\equiv0$ in $\F$.
\end{proof}

The sixth roots of unity $\pm1,\pm r,\pm r^2$ have distinct residues
$\pm1,\pm\rho,\pm\rho^2$, whence the following rule.

\begin{lemma}[three-repeat rule]\label{lem:three-repeat}
Let $K=\Delta_1\Pi_1 H_r(u)\Pi_2\Delta_2$ with $v(u)\ne0$, permutation matrices
$\Pi_i$ and diagonal $\Delta_i$ with nonzero entries, and let $i\ne i'$ be rows
of $K$. \textup{(a)} If the ratios $K_{ik}/K_{i'k}$ have the same valuation
and leading coefficient at several columns $k$, they are equal there.
\textup{(b)} At most three columns carry equal ratios; if exactly three do,
the two rows form $A$ or $D$ and the columns form $G$. The same holds for
columns. Consequently no $3\times3$ submatrix of $K$ has rank one, a
$3\times2$ submatrix of rank one consists of the rows $G$ and the columns of
$A$ or of $D$, and the valuation differences of two rows of $K$ take at most
two values.
\end{lemma}

\begin{proof}
Without the diagonal factors, a row ratio is a sixth root of unity times $u^e$,
$e\in\{-2,\dots,2\}$. Its valuation determines $e$, and then its leading
coefficient determines the root. This proves (a). (b) is a check of the $21$
row pairs and $21$ column pairs of~\eqref{eq:petrescu}, and the last statement
follows from Lemma~\ref{lem:petrescu-basic}(e).
\end{proof}

\section{The edge classification and the graph argument}\label{sec:skeleton}

\begin{definition}\label{def:labels}
Let $S$ be a complete set, $k\ne l$ and $H=H^{kl}$. The edge $\{k,l\}$ of the
complete graph on the eight bases is labelled $P$ if $v(H_{ij})\ne0$ for some
$i,j$; $D$ if all $H_{ij}$ are units and $\red H=J$, i.e.\ $v(H_{ij}-1)>0$;
and $U$ otherwise. It is \emph{deep} if $H\equiv J\pmod g$, i.e.\
$v(H_{ij}-1)\ge3$ for all $i,j$.
\end{definition}

\begin{lemma}\label{lem:labels-sym}
The label and deepness do not depend on the order of $k,l$, on the reference
row and column, or on rephasing. A deep edge is a $D$-edge.
\end{lemma}

\begin{proof}
By Lemma~\ref{lem:cross}, $H^{lk}=((H^{kl})\inv)^\T$, and for a unit $x$,
$v(x^{-1})=0$ and $v(x^{-1}-1)=v(x-1)$. A change of reference replaces the
entries by cross-ratios of $H$, which reduce to $1$ (are $\equiv1\bmod g$) if
the $H_{ij}$ do. If some $v(H_{ij})\ne0$, the cross-ratio $H_{ij}H_{00}/(H_{i0}H_{0j})$
witnesses this in every normalization.
\end{proof}

By Lemma~\ref{lem:reshad}, a $U$-edge has a residual Hadamard matrix
$\red H\ne J$, so $\rank\red H\ge2$.

\begin{theorem}\label{thm:local}
Let $S$ be a non-standard complete set of MUBs in $\C^7$, and let $a,b,c,d$ be
distinct bases.
\begin{enumerate*}[label=(\alph*),itemjoin={\ }]
\item\label{it:UUU} The edges $ab,bc,ca$ are not all $U$.
\item\label{it:Dtrans} If $ab$ and $bc$ are $D$, then $ac$ is $D$.
\item\label{it:DK4} The six edges among $a,b,c,d$ are not all $D$.
\item\label{it:PPU} If $ab,bc$ are $P$, then $ac$ is not $U$.
\item\label{it:PPD} If $ab,bc$ are $P$, then $ac$ is not $D$.
\item\label{it:DPU} If $ab$ is $D$ and $bc$ is $P$, then $ac$ is not $U$.
\item\label{it:orient} There is a relation $o$ such that every $P$-edge $xy$
  satisfies $o(x,y)$ or $o(y,x)$, and no triangle of $P$-edges $x,y,z$ has
  $o(x,y)$, $o(y,z)$, $o(x,z)$.
\end{enumerate*}
\end{theorem}

Item \ref{it:UUU} is Theorem~\ref{thm:Utriangle} and holds for any three
pairwise unbiased bases. Items \ref{it:Dtrans} and \ref{it:DK4} follow from
Theorem~\ref{thm:Ddeep} (every $D$-edge of a non-standard set is deep) and
Theorem~\ref{thm:deep-local} (deep edges form cliques of size at most three).
Items \ref{it:PPU}--\ref{it:orient} are Theorems~\ref{thm:PPU},
\ref{thm:PPD}, \ref{thm:DPU} and~\ref{thm:orient}. Non-standardness is used
only through Theorem~\ref{thm:Ddeep}.

\begin{lemma}\label{lem:graph1}
Let $\mathrm{lab}$ be a labelling by $\{P,U,D\}$ of the edges of the complete
graph on a set $V$ with $|V|\ge7$ satisfying \ref{it:UUU}--\ref{it:DPU}. Then
some four vertices have all six edges labelled $P$.
\end{lemma}

\begin{proof}
Let $N_\ell(x)$ be the set of $y$ with $\mathrm{lab}(xy)=\ell$. By
\ref{it:PPU} and \ref{it:PPD}, $P$ is transitive. No vertex $x$ has both a
$P$-edge $xy$ and a $D$-edge $xz$: $yz$ is not $U$ by \ref{it:DPU}, not $D$
(else $xy$ is $D$ by \ref{it:Dtrans}) and not $P$ (else $xz$ is $P$). Three
$D$-neighbours of $x$ would be pairwise $D$-adjacent by \ref{it:Dtrans} and
form a $D$-$K_4$ with $x$, so $|N_D(x)|\le2$. If there is no $P$-$K_4$, then likewise
$|N_P(x)|\le2$, hence $|N_P(x)|+|N_D(x)|\le2$ for all $x$. For any $w$ this
gives $|N_U(w)|\ge4$. Pick $x\in N_U(w)$; by \ref{it:UUU},
$N_U(w)\setminus\{x\}\subseteq N_P(x)\cup N_D(x)$, which has at most two
elements, a contradiction.
\end{proof}

\begin{lemma}\label{lem:graph2}
If $o$ is as in Theorem~\ref{thm:local}\ref{it:orient}, no four vertices are
pairwise $P$-adjacent.
\end{lemma}

\begin{proof}
If $a,b,c,d$ are pairwise $P$-adjacent, two of the three edges at $a$ are
oriented alike, say
$a\to y$, $a\to z$ (the incoming case is symmetric). If $y\to z$, then
$a,y,z$ is transitive; if $z\to y$, then $a,z,y$ is.
\end{proof}

\begin{proof}[Proof of the Main Theorem from Theorem~\ref{thm:local}]
For a non-standard $S$, Lemma~\ref{lem:graph1} with $|V|=8$ contradicts
Lemma~\ref{lem:graph2}.
\end{proof}

\section{Transitions with a non-unit cross-ratio: Theorem P}\label{sec:P}

\begin{theoremP}
Let $H$ be a DCH with $v(H_{ij})\ne0$ for some $i,j$. Then there are a
primitive cube root of unity $r$, a number $u\in\C$ with $|u|=1$ and $v(u)>0$,
permutations $\pi_1,\pi_2$ of $\F$ and unimodular diagonal matrices
$\Delta_1,\Delta_2$ such that
$H_{ij}=(\Delta_1)_{ii}\,H_r(u)_{\pi_1(i)\pi_2(j)}\,(\Delta_2)_{jj}$.
\end{theoremP}

We show that the valuation table $W_{ij}=v(H_{ij})$ is $c\,\sigma$ ($c>0$) up
to permutations and potentials, then recover $H$ from its leading coefficients
and lift exactly. Recall that $H\inv$, $H^\T$, $(H\inv)^\T$ are DCHs.

\subsection{Valuation classes}

Rows $i,i'$ are in the same \emph{row class} if $W_{i\cdot}-W_{i'\cdot}$ is
constant, i.e.\ (as $W_{i0}=0$) if $W_{i\cdot}=W_{i'\cdot}$; column classes
are defined likewise. As some entry is a non-unit and $W_{0\cdot}=0$, there are
at least two row classes.

\begin{lemma}[extremes repeat]\label{lem:extremes}
For rows $i\ne i'$, the minimum and the maximum of $j\mapsto W_{ij}-W_{i'j}$
are each attained at least twice. The same holds for columns.
\end{lemma}

\begin{proof}
Apply Lemma~\ref{lem:lowest} to $\sum_jH_{ij}/H_{i'j}=0$ and to
$\sum_jH_{i'j}/H_{ij}=0$.
\end{proof}

Fix a row class $\mathcal A\ni a$ with $|\mathcal A|\le 6$. For
$i\in\mathcal A$ the ratios $x_{ij}=H_{ij}/H_{aj}$ are units; let
$R_{jk}=\sum_{i\in\mathcal A}\red{x_{ij}}/\red{x_{ik}}$ ($j,k\in\F$).

\begin{lemma}[class Gram matrix]\label{lem:classgram}
$R^2=0$, $R_{jj}=|\mathcal A|$, and $R_{jk}=0$ if $j\ne k$ and
$W_{bj}-W_{aj}>W_{bk}-W_{ak}$ for every row $b\notin\mathcal A$.
\end{lemma}

\begin{proof}
$(R^2)_{jl}=\sum_{i,i'\in\mathcal A}(\red x_{ij}/\red x_{i'l})
\sum_k\red x_{i'k}/\red x_{ik}$, and the inner sum is the residue of
$\sum_kH_{i'k}/H_{ik}=7\delta_{ii'}$, i.e.\ $0$. For the last claim reduce
$\sum_b (H_{bj}/H_{aj})/(H_{bk}/H_{ak})=0$: the terms with $b\in\mathcal A$
are units and the others have positive valuation.
\end{proof}

\begin{proposition}[strong connectivity]\label{prop:strong}
The digraph on $\F$ with an arrow $j\to k$ ($j\ne k$) whenever
$W_{bj}-W_{aj}\le W_{bk}-W_{ak}$ for some $b\notin\mathcal A$ is strongly
connected; likewise with rows and columns exchanged.
\end{proposition}

\begin{proof}
Otherwise some nonempty proper $s\subset\F$ has no arrow to its complement, so
$R_{jk}=0$ for $j\in s$, $k\notin s$, and $R$ is block triangular. Then $R_{ss}^2=(R^2)_{ss}=0$, so
$0=\operatorname{tr}R_{ss}=|s|\,|\mathcal A|$, which is nonzero in
characteristic $7$.
\end{proof}

\begin{corollary}\label{cor:three}
There are at least three row classes and at least three column classes.
\end{corollary}

\begin{proof}
If there are exactly two row classes $\mathcal A\ni a$ and $\mathcal B\ni b$,
then $j\to k$ means $f(j)\le f(k)$ for $f=W_{b\cdot}-W_{a\cdot}$, and strong
connectivity forces $f$ to be constant, i.e.\ $b\in\mathcal A$. For columns
use $H^\T$.
\end{proof}

\begin{proposition}[class size]\label{prop:size3}
Every row class and every column class has at most three elements.
\end{proposition}

\begin{proof}
Suppose a row class $\mathcal A$ has at least four rows; after adding
potentials they vanish identically, and at most three rows lie outside. For
columns $j,k$, $\delta_i=W_{ij}-W_{ik}$ vanishes on $\mathcal A$, and by
Lemma~\ref{lem:extremes} its extremes are attained twice. If $\delta$ had
entries of both signs, both extremes would be attained twice outside
$\mathcal A$, requiring four outside rows. So the distinct column vectors form
a strictly increasing chain. If at most two rows lie outside, each step of the
chain has its maximum at both of them, so they differ by a constant and there
are at most two row classes, contrary to Corollary~\ref{cor:three}. So
exactly three rows lie outside. A step with all three outside increments
positive would leave no arrow of Proposition~\ref{prop:strong} back across it.
As the maximum is attained twice, each step has increments $(d,d,0)$ up to
order, $d>0$. If two
consecutive steps had their zeros in different positions, their sum would
have a unique maximum, contrary to Lemma~\ref{lem:extremes}. So the zero is
always in the same position, and that outside row is constant, i.e.\ lies in
$\mathcal A$.
\end{proof}

\subsection{Exactly three classes}

\begin{proposition}\label{prop:threeclasses}
If there are exactly three row classes, then there are exactly three column
classes and, after permuting rows and columns and adding potentials,
\begin{equation}\label{eq:sigma}
  W=c\,\sigma,\qquad c>0,
\end{equation}
with row and column blocks $G,A,D$ of sizes $3,2,2$. Moreover, the six blocks
of leading coefficients outside $G\times G$, $A\times D$, $D\times A$ have
rank one.
\end{proposition}

\begin{proof}
\emph{Step 1: sizes $(2,2,3)$.} By Proposition~\ref{prop:size3} the classes
have sizes $(1,3,3)$ or $(2,2,3)$. Call them $\mathcal A,\mathcal B,\mathcal C$
by non-decreasing size and add potentials so that the valuations in column $j$
are $(0,x_j,y_j)$; put $z=x-y$. For the classes $\mathcal A,\mathcal B,\mathcal C$, an
arrow $j\to k$ of Proposition~\ref{prop:strong} means that some coordinate of
$V_{\mathcal A}=(x,y)$, $V_{\mathcal B}=(-x,-z)$, $V_{\mathcal C}=(-y,z)$
respectively does not decrease from $j$ to $k$. Suppose
$|\mathcal A|=1$. If $x_i<x_j$ and $y_i<y_j$, the row of $\mathcal A$ alone
attains the minimum in $\sum_bH_{bj}/H_{bi}=0$, contrary to
Lemma~\ref{lem:extremes}. So $x_i<x_j$ implies $y_i\ge y_j$ and $z_i<z_j$, so
$V_{\mathcal B}$ strictly decreases from $i$ to $j$ and the digraph of
$\mathcal B$ has no arrow from smaller to larger $x$, against strong
connectivity as $x$ is not constant.

\emph{Step 2: isolated points.} For $T\in\{\mathcal A,\mathcal B\}$ let $G_T$
be the graph on $\F$ with $j\sim k$ if both coordinates of $V_T(j)-V_T(k)$ are
nonzero and of the same sign. Scale the second row of $T$ to have the
valuations of the first, and let $u_j$ be the residue of their ratio in column
$j$. For $j\sim k$ the two rows of $T$ form the lowest or highest layer of a
column-ratio sum, so $u_j=-u_k$, and row orthogonality gives
$\sum_ju_j=\sum_ju_j^{-1}=0$. Hence $G_T$ is bipartite. Let its components
have bipartition sizes $p_\ell,q_\ell$, put $m_\ell=p_\ell-q_\ell$ and
$u=\pm t_\ell$ on component $\ell$; then
$\sum_\ell m_\ell t_\ell=\sum_\ell m_\ell/t_\ell=0$. If $G_T$ has an edge,
then $\sum_\ell|m_\ell|$ is odd and less than $7$. One nonzero $m_\ell$ is
impossible, and with two, eliminating $t_2$ gives $m_1^2\equiv m_2^2\pmod7$,
so $|m_1|=|m_2|$, against oddness. So at least three components are
unbalanced, and as three components with $\ge3$ vertices each need nine
vertices, $G_T$ has an isolated point.

\emph{Step 3: $x$ takes two values.} As $x=y+z$, $x_i<x_j$ implies $i\sim j$
in $G_{\mathcal A}$ or $G_{\mathcal B}$. Let $p$ be isolated in
$G_{\mathcal A}$ and $q$ in $G_{\mathcal B}$; then $x_p=x_q$. Every column $j$
with $x_j\ne x_p$ is adjacent to $q$ in $G_{\mathcal A}$ and to $p$ in
$G_{\mathcal B}$, so two such columns are not adjacent (no triangles) and have
equal $x$. Replacing $H$ by $H\inv$ if necessary, $x=0$ on a set $X\ni p,q$ and
$x=d>0$ on $Y=\F\setminus X\ne\emptyset$.

\emph{Step 4: $y$ has no middle values.} Let $a=\min_Yy$, $b=\max_Yy$.
Isolation gives $y_p\ge b$ and $y_q\le a-d$. If $\min_Xy<a-d$, the columns
attaining it would have no outgoing arrow for $\mathcal C$ (they are strictly
larger in both coordinates of $V_{\mathcal C}$); the case $\max_Xy>b$ is
symmetric. So $y_q=a-d$, $y_p=b$. Suppose $m\in X$ has $a-d<y_m<b$, and put
$l=q$, $h=p$. A column of $Y$ with $y=b$ is adjacent in $G_{\mathcal A}$ to
$l$ and $m$, so $u_l=u_m$; one with $y=a$ is adjacent in $G_{\mathcal B}$ to
$m$ and $h$, so $u'_m=u'_h$ (where $u'$ is the ratio for $\mathcal B$). Normalize the
leading coefficients of the first row of $\mathcal A$ to $1$ and let $n_j$ be
those of the first row of $\mathcal B$. For the column pairs $(l,m)$, $(m,h)$,
$(l,h)$ the lowest layer of the column-ratio sum is
$\mathcal A\cup\mathcal B$, giving
\[
  2+(1+\tfrac{u'_m}{u'_l})\tfrac{n_m}{n_l}=0,\quad
  1+\tfrac{u_h}{u_m}+2\tfrac{n_h}{n_m}=0,\quad
  1+\tfrac{u_h}{u_m}+(1+\tfrac{u'_m}{u'_l})\tfrac{n_h}{n_l}=0 .
\]
The last two give $(1+u'_m/u'_l)n_m/n_l=2$ and the first gives $-2$, so $4=0$.
If $b>a$, the low columns of $X$ together with the columns of $Y$ with $y=a$
have no outgoing arrows for $\mathcal C$. Hence $a=b$, the points $(x_j,y_j)$
are $(0,a-d)$, $(0,a)$, $(d,a)$, and after adjusting the potential of
$\mathcal C$ the table is $d\,\mathrm{diag}(0,1,-1)$ on the three row classes
and three column groups.

\emph{Step 5: sizes and rank one.} Comparing two rows of different classes
with Lemma~\ref{lem:extremes} shows that each column group has at least two
elements, so the column sizes are $3,2,2$ in some order. If two row classes
$\mathcal X,\mathcal Y$ have their difference minimal exactly on one column
group $Z$ (every $Z$ arises so), Lemma~\ref{lem:lowest} gives
$L_{\mathcal XZ}(L_{\mathcal YZ}\inv)^\T=0$ for the leading coefficient blocks;
if $|Z|=2$ both blocks have rank one. With columns likewise, a block has rank
one unless its row and column groups both have size three, so at most one of
the six blocks fails. Exchanging the last two column groups gives the cyclic form
$c\begin{psmallmatrix}0&0&0\\0&0&1\\0&-1&0\end{psmallmatrix}$, invariant
under simultaneous cyclic relabelling; the six blocks are its off-diagonal
blocks. After a cyclic relabelling the two blocks between the row groups $G,A$
and the column groups $G',A'$ have rank one; scale them to all-ones blocks.
Let $k_B=|G|$, $n_B=|A|$, $k_C=|G'|$, $n_C=|A'|$. Comparing rows of $A$ with
rows of $G$ (lowest layer $G'\cup A'$), the leading block $M$ on $G\times G'$
has constant entrywise-inverse row sums $b$; comparing columns $G'$ with $A'$
(lowest layer $G\cup A$), $M$ has constant column sums $a$; comparing columns
$D'$ with $A'$ (lowest layer $G$), $H_{GD'}$ has zero column sums. Summing a
column of the Gram relation $M(M\inv)^\T+n_CJ+H_{GD'}(H_{GD'}\inv)^\T=0$ of $G$
gives $ab=-k_Bn_C$, and the same argument for $(H\inv)^\T$ (whose table is the
transposed cyclic form) gives $ab=-k_Cn_B$. So $n_B/k_B=n_C/k_C$ in $\F$; the
possible values $1,2/3,3/2$ are distinct mod $7$, so the sizes match group by
group, the possibly exceptional block lies on the diagonal, and all six
off-diagonal blocks have rank one. A cyclic relabelling puts the triple first,
and swapping $A,D$ makes $c>0$.
\end{proof}

\subsection{At least four classes on both sides}

\begin{proposition}\label{prop:fourclasses}
The rows and the columns of $W$ cannot both have at least four classes.
\end{proposition}

This is the longest case analysis. Its complete proof is given in Section~S1
of the supplementary material; it uses only Lemmas~\ref{lem:ac},
\ref{lem:lowest}, \ref{lem:extremes}, Propositions~\ref{prop:strong}, \ref{prop:size3},
\ref{prop:threeclasses}, Corollary~\ref{cor:three} and
$\operatorname{char}\kk=7$. By Proposition~\ref{prop:size3} an axis with
$m\ge4$ classes has class sizes $(3,2,1,1)$ or $(2,2,2,1)$ if $m=4$,
$(3,1,1,1,1)$ or $(2,2,1,1,1)$ if $m=5$, and $(2,1,1,1,1,1)$ or $(1^7)$
otherwise. (1) \emph{No class has three elements.} For sizes $(1,1,2,3)$,
ordering the columns by $2y-x$ ($x$, $y$ the valuations of the second single
row and of the double class, relative to the first single row) forces both
end segments to be column classes of size three, against strong
connectivity; for $(1,1,1,1,3)$, incomparable column vectors contradict the
leading coefficients, and a chain of comparable ones is excluded at its ends.
(2) \emph{Six classes.} With the double class normalized to zero, the column
vectors of the five single rows have a least and a greatest element $q\le p$;
the coordinates where $p-q$ is maximal number two to five, and each case is
contradictory, mainly because the leading coefficients at the zero and at the
maximal entries form matrices with $X^\T Y=XY^\T=0$. (3) \emph{Seven classes on
both axes.} After normalizing a column $k$, the rows are partially ordered by
domination. Weighting comparable pairs by the size of their equality sets
yields either a Fano plane, excluded by a sign count, or a column $k$ with at
least $13$ comparable pairs and large weight. At this column the order has a
least or a greatest row, since otherwise the graph of incomparable pairs is
connected and has too many cycles or too few pairs of minimal support; but
such a row cannot exist, as the leading coefficients at its zeros form a
matrix with row and column sums $-1$ that leaves too few pairs of minimal
support. (4) \emph{Two double classes.} Every extremal layer of size two or
three of their difference contains two columns of one class, so an axis with
four or five classes faces at most six classes. This leaves $4/4$, $4/5$ and
$5/5$. (5) For $4/4$ the argument turns on \emph{exclusive} extremes, where a
double class alone attains an extreme of a column difference: pairs of double
classes without an exclusive class correspond on the two axes, and the cases
of two, one or no such pairs are contradictory. For $4/5$ the three double row
classes are ordered along a double column difference. For $5/5$ all extremal
layers have at most three elements, and the cases of none, one or two corner
blocks of leading coefficients of rank two are excluded in turn. (The
formalization verifies $4/4$ and $5/5$ along a different route, by a finite
propagation certificate checked by the Lean kernel.)

By Corollary~\ref{cor:three} and
Propositions~\ref{prop:threeclasses}--\ref{prop:fourclasses} (for $H$ and
$H^\T$), \eqref{eq:sigma} holds.

\subsection{The leading-coefficient normal form}

Assume~\eqref{eq:sigma} and let $L_{ij}=\ac(H_{ij})$, defined up to row and
column scalings once the potentials are fixed. The block $A\times A$ has
valuation $c$ above the potentials, $D\times D$ has $-c$, and the others $0$.

\begin{proposition}\label{prop:normalform}
Possibly after replacing $H$ by $(H\inv)^\T$ and exchanging $A,D$, and after
scalings and permutations within the blocks,
\begin{equation}\label{eq:leading}
  L=\begin{pmatrix}
    M_0 & h_0\one^\T & J\\
    \one h_0^\T & \chi E & N_0\\
    J & N_0 & \chi^{-1}E
  \end{pmatrix},\quad
  h_0=\begin{pmatrix}4\\2\\1\end{pmatrix},\quad
  (M_0)_{ij}=\frac{3h_ih_j}{h_i+h_j},\quad
  N_0=\begin{pmatrix}2&4\\4&2\end{pmatrix},
\end{equation}
with $\chi\in\kk^\times$. By Lemma~\ref{lem:petrescu-basic}(d) this is the
leading coefficient matrix of $H_r(t)$ if $\red r=4$, $v(t)=c$, $\ac(t)=\chi$.
\end{proposition}

\begin{proof}
\emph{Off-diagonal blocks.} Write $L=\begin{psmallmatrix}M&*&*\\ *&X&*\\
*&*&Y\end{psmallmatrix}$. By Proposition~\ref{prop:threeclasses} we may scale
$G\times D$, $D\times G$ to $J$ and $G\times A$, $A\times G$ to $h\one^\T$,
$\one k^\T$. Comparing $G$ with $A$ (lowest layer $A$) and transposing, $X\inv$
has zero row and column sums; comparing $D$ with $G$ gives the same for $Y$.
So $X=\chi E$, $Y=\psi E$. Comparing $A$ with $D$ on $G$ gives
$\sum h_i=\sum k_j=0$. Comparing $A$ with $G$ (lowest layer $G\cup D$), the
block $A\times D$ has constant row sums. Comparing the two rows of $A$ ($G$
contributes $3$, $A$ contributes $-2$), the ratio of the two rows of
$A\times D$ and its inverse both sum to $-1$, so the ratios are the primitive
cube roots $2,4$, and after swapping the columns of $D$ the block is a multiple
of $N_0$. The same holds for $D\times A$, and a common scaling of $A$ makes
both equal to $N_0$. Comparing $D$ with $A$ on $A\cup D$ gives
$N_0(X\inv)^\T+Y(N_0\inv)^\T=0$, i.e.\ $\chi\psi=1$. The comparisons $A/G$,
$G/D$ and their transposes give $M\inv k=\one$, $M\one=h$,
$(M\inv)^\T h=\one$, $M^\T\one=k$, and the Gram relations of $G$ read
\begin{equation}\label{eq:Ggram}
  M(M\inv)^\T=-2J-2h(h\inv)^\T,\qquad M^\T M\inv=-2J-2k(k\inv)^\T .
\end{equation}

\emph{The $3\times3$ block, $M$ invertible.} By~\eqref{eq:Ggram} the columns
of $M\inv$ lie in $\spn(\one,h\inv)$ and its rows in $\spn(\one,k\inv)$ (these
pairs are independent, as $h,k$ have nonzero entries summing to $0$).
$M\inv k=\one$ and $(M\inv)^\T h=\one$ then give
$M_{ij}=3h_ik_j/(h_i+k_j+uh_ik_j)$ for some $u\in\kk$. The $h_i$ are distinct
(else two rows of $M$ coincide), and so are the $k_j$. Write
$\prod_i(T-h_i)=T^3+aT-e_0$ and $\prod_j(T-k_j)=T^3+bT-d_0$. Clearing
denominators in $M\one=h$, the cubic
$F(T)=-T^3+b(5T+4uT^2-u^2T^3)+d_0(1+uT-u^2T^2-u^3T^3)$ vanishes at the $h_i$;
its constant term is nonzero, so $F=-(d_0/e_0)(T^3+aT-e_0)$. If $u\ne0$, the
quadratic coefficients give $b=2d_0u$ and, transposed, $a=2e_0u$, and the
linear coefficient gives $2b=-(d_0/e_0)a=-b$, a contradiction. So $u=0$,
$d_0=e_0$, $a=b=0$, and $h$, $k$ consist of the cube roots of $e_0$. Scaling
the rows of $G$ and $A$ by $\lambda$ and the columns of $D$ by $\lambda^{-1}$
($\lambda^3=e_0^{-1}$) and reordering gives $h=k=h_0$ and $M=M_0$.

\emph{The block is invertible for $H$ or for $(H\inv)^\T$.} It remains to
show that $M$ and the block $(M\inv)^\T$ of $(H\inv)^\T$ are not both
singular. If a $3\times3$ matrix $Z$ with nonzero entries and $Z\inv$ are both
singular, then $Z$ has two proportional rows or columns. Indeed, scale the
first row and column to $\one$ and let $x,y,w,z$ be the entries in positions
$(2,2),(2,3),(3,2),(3,3)$. Then $\det Z=P-Q$ and $\det Z\inv=P/(xz)-Q/(yw)$
with $P=(x-1)(z-1)$, $Q=(y-1)(w-1)$. If $P=Q=0$, one of $x,z$ and one of
$y,w$ equal $1$, so a row or column equals the first one; otherwise $xz=yw$
and $x+z=y+w$, so $\{x,z\}=\{y,w\}$ and two rows or two columns are equal.

The table of $(H\inv)^\T$ is $c\sigma$ after exchanging $A$ and $D$, and its
block on $G\times G$ is $(M\inv)^\T$. The normalization below is preserved,
because the blocks $G\times D$ and $A\times G$ of $(H\inv)^\T$ (after this
exchange) are the transposed entrywise inverses of the blocks $A\times G$ and
$G\times D$ of $H$. Rows of $(M\inv)^\T$ correspond to columns of $M$, so it
suffices to show that $M$ has no two proportional rows. For this
we scale instead $G\times D$ and $A\times G$ to $J$ (both have rank one), so
that $G\times A=hd^\T$, $D\times G=sk^\T$, and put $N=L_{A\times D}$. The
lowest layers of the comparisons $A/G$ (on $G\cup D$), of columns $G/D$ (on
$G\cup A$) and of columns $A/D$ (on $G$) show that $M\inv$ has constant row
sums $c'$, $N$ has row sums $-c'$, $M$ has constant column sums $a'$, $N\inv$
has column sums $-a'$, and $\sum_ih_i=0$. The Gram relations of the rows and
columns of $G$ are
\begin{equation}\label{eq:Ggram2}
  M(M\inv)^\T+2J+2h(h\inv)^\T=0,\qquad (M\inv)^\T M+2J+2k\inv k^\T=0 .
\end{equation}
Summing a column of the first gives $a'c'+6=0$, so $a'c'=1$, and after
scaling $G$-rows by $1/a'$ and $D$-columns by $a'$ we have $a'=c'=1$. The two
rows of $N$ have sum $-1$ and are distinct, since equal rows and inverse
column sums $-1$ would force all entries to be $-2$.

Suppose rows $1,2$ of $M$ are proportional; as their inverse sums agree, they
are equal. Let $p_j=1/M_{1j}$. Then $\sum_jp_j=1$, the third row is
$(1-2/p_j)_j$ by the column sums (so $p_j\ne2$), and its inverse sum gives
$\sum_jp_j/(p_j-2)=1$. The $(1,2)$ entry of~\eqref{eq:Ggram2} gives
$3+2+2h_1/h_2=0$, i.e.\ $h_1=h_2$, and then $h_3=-2h_1$; so rows $1,2$ of $L$
coincide. If all $p_j$ were equal, then $p_j=1/3$ and $\sum_jp_j/(p_j-2)=5$.
By~\eqref{eq:Ggram2}, $(M\inv)^\T M+2J$ has rank one, and its $(i,j)$ entry is
$\alpha_i/p_j+\beta_i$ with $\alpha_i=2p_i-2p_i/(p_i-2)$,
$\beta_i=2+p_i/(p_i-2)$. As $(1/p_j)_j$ and $\one$ are independent, $\lambda
\alpha+\mu\beta=0$ for some $(\lambda,\mu)\ne0$, and multiplying by $p_i-2$,
the nonzero polynomial $\lambda(2X^2-6X)+\mu(3X-4)$ vanishes at $p_1,p_2,p_3$.
So after renumbering the columns of $G$, $p_1=p_2=p\ne p_3=q=1-2p$, and
$2p/(p-2)+q/(q-2)=1$ becomes $p^2=-1$. In particular $p\notin\F$. Now the
first two columns of $M$ coincide as well, so the first two rows of
$(M\inv)^\T$ coincide, and the argument above, applied to $(H\inv)^\T$, shows
that columns $1,2$ of $L$ coincide.

Let $\delta$ be the first column of $D$ and $\alpha$ the first row of $A$.
Multiplying row $2$ of $H$ by $H_{1\delta}/H_{2\delta}$ and column $2$ by
$H_{\alpha1}/H_{\alpha2}$, which are unimodular with residue $1$, we may
assume $H_{1\delta}=H_{2\delta}$ and $H_{\alpha1}=H_{\alpha2}$. Let $\tau$
exchange the indices $1,2$ of $G$ on both axes and $H'_{ij}=H_{\tau i,\tau
j}$. If $H'=H$, rows $1$ and $2$ of $H$ agree in the five columns outside
$\{1,2\}$, and their orthogonality would need two unimodular numbers with sum
$-5$. Otherwise, as $L$ and $W$ are invariant under $\tau$, $H'_{ij}/H_{ij}$
has residue $1$; let $v(\eta)=\min_{i,j}v(H'_{ij}/H_{ij}-1)>0$ and let
$\Delta\ne0$ be the residue of $(H'/H-1)/\eta$. Then
$\Delta_{\tau i,\tau j}=-\Delta_{ij}$, and $\Delta_{ij}=0$ if $i,j\notin
\{1,2\}$. For rows $i\ne l$, subtracting $\sum_jH_{ij}/H_{lj}=0$ from the same
identity for $H'$, dividing by $\eta x$ with $v(x)=\min_jv(H_{ij}/H_{lj})$ and
reducing gives
\begin{equation}\label{eq:firstdelta}
  \textstyle\sum_{j\in S}\ac(H_{ij}/H_{lj})\,(\Delta_{ij}-\Delta_{lj})=0,
\end{equation}
$S$ the lowest layer. Let $d_j=\Delta_{1j}$. For $l\notin\{1,2\}$ the entries
$\Delta_{l1}=-\Delta_{l2}$ carry equal weights, as columns $1,2$ of $L$ agree,
so in~\eqref{eq:firstdelta} for the pairs $(1,l)$ and $(l,1)$ only $d$
appears. The pair $(1,2)$ gives $\sum_jd_j=0$. For $a\in A$, the pair $(a,1)$
(lowest layer $G\cup D$, weights $p_j$ on $G$ and $N_{aj}$ on $D$) gives
$\sum_{j\in G}p_jd_j+\sum_{j\in D}N_{aj}d_j=0$; as the rows of $N$ are
distinct with equal sums, $d$ is constant on $D$, and $d_\delta=0$ by the
normalization. The pair $(1,a)$ has the two-point lowest layer $A$ with
opposite leading coefficients (Lemma~\ref{lem:lowest}), so $d=\beta$ on $A$.
The pair $(1,3)$ (all columns, weights $1/(p_j-2)$ on $G$, $h_1/h_3=-1/2$ on
$A$, $1$ on $D$) completes the system for $x=d_1+d_2$, $y=d_3$, $\beta$:
\[
  x+y+2\beta=0,\qquad px+qy=0,\qquad \frac{x}{p-2}+\frac{y}{q-2}-\beta=0 .
\]
Its determinant is $-p(2p-1)(3p-1)/((p-2)(q-2))\ne0$, as $p\notin\F$, so row
$1$ of $\Delta$ is supported on columns $1,2$ with $\Delta_{11}+\Delta_{12}=0$.
The same argument for $(H\inv)^\T$, whose first layer is $-\Delta^\T$, shows
that column $1$ of $\Delta$ is supported on rows $1,2$ with
$\Delta_{11}+\Delta_{21}=0$. Since $\Delta_{21}=-\Delta_{12}$, we get
$\Delta_{11}=-\Delta_{11}$, so $\Delta_{11}=\Delta_{12}=\Delta_{21}=0$, and by
the $\tau$-antisymmetry rows and columns $1,2$ of $\Delta$ vanish; hence
$\Delta=0$, a contradiction. (The formalization proves this step along a
different route, through an explicit parametrization of a singular block,
\Lean{standard\_face}.)
\end{proof}

\subsection{Exact lifting}

Fix a primitive cube root $r$ with $\red r=4$. By
Proposition~\ref{prop:normalform}, after permutations, unimodular scalings and
possibly $H\mapsto(H\inv)^\T$, there is $t$ with $v(t)=c>0$ such that, up to
row and column factors, $H_{ij}=H_r(t)_{ij}(1+U_{ij})$ with $v(U_{ij})>0$. We
adjust the factors so that the first row and column of $U$ vanish, and replace
$t$ by the $(3,3)$ entry of the rescaled matrix (as $H_r(t)_{33}=t$), so that
$U_{33}=0$ without changing $v(t)$, $\ac(t)$. Let $\mathcal F(t,U)=0$ be the
system of the $84$ row- and column-ratio equations, each
$\sum_kH_{ik}/H_{i'k}=0$ divided by the power of $t$ of its lowest term, so that
it is integral in $(t,U)$ and can be specialized at $t=0$. By
Lemma~\ref{lem:petrescu-basic}(a), $\mathcal F(t,0)=0$ for all $t$.

\begin{lemma}[boundary equations]\label{lem:boundary}
Let $R=\kk[\epsilon]/(\epsilon^3)$ and let $U$ be a matrix over $R$ with
$U\equiv0\pmod\epsilon$, vanishing first row and column and $U_{33}=0$, such
that $\mathcal F(0,U)=0$. Then $U\equiv0\pmod{\epsilon^2}$. Over
$\kk[\epsilon]/(\epsilon^2)$ the solutions form a space of dimension at most
one.
\end{lemma}

\begin{proof}
Work with $H_r(1)\circ(1+U)$ over $R$ up to row and column scalings
$\equiv1$. The two-term boundary equations make the columns of $G\times A$ and
$G\times D$ proportional, and similarly for the transposes. As in
Proposition~\ref{prop:normalform} one normalizes to
$\begin{psmallmatrix}M&h\one^\T&J\\ \one k^\T&\chi E&N\\ J&N&\chi^{-1}E
\end{psmallmatrix}$: the two row ratios of $A\times D$ are roots of
$Z^2+Z+1$, whose roots differ by a unit, so they are exactly $\rho,\rho^2$.
As $M$ is invertible over $R$, $3(M\inv)_{ij}=h_i^{-1}+k_j^{-1}+u$ with
$u\in\epsilon R$. Put $\prod_i(T-h_i)=T^3+aT-e$ and $\prod_j(T-k_j)=T^3+bT-d$.
The relation $M\one=h$ says that $3\partial_CP-P$ vanishes at $T=h_i$,
$C=1+uT$, where $P(T,C)=T^3+bC^2T+dC^3$. As the three roots differ by units,
comparing coefficients gives $a/e+5b/d+u=b/d+5a/e+u=0$ and
$4bu-du^2=3du^2=0$. Hence $u^2=0$, so $u\in\epsilon^2R$. Modulo $\epsilon^2$
we get $a=b=0$, and after a unique rescaling with $\lambda\equiv1$ the vectors
$h,k$ are the cube roots of unity in the original order. The only remaining
freedom is $\chi$, a change of parameter, which $U_{33}=0$ kills. Over
$\kk[\epsilon]/(\epsilon^2)$ the same computation shows that the first-order
coefficient of $u$ is a linear function of the perturbation whose kernel is
the parameter direction.
\end{proof}

\begin{lemma}[exact tangent vector]\label{lem:tangent}
Let $x=(1,r,r^2)^\T$, $y=(1,r^2,r)^\T$, $S=\begin{psmallmatrix}0&1\\1&0
\end{psmallmatrix}$, and let $K(t)$ be the symmetric matrix with
$K_{GD}=K_{AD}=0$, $K_{GA}=(x+t^2y)\one^\T$, $K_{AA}=3tS$, $K_{DD}=-3tS$,
and, for $i,j\in G$, $K_{ii}=-2(rx_i+r^2t^2y_i)$ and
$K_{ij}=r^2y_iy_j+rt^2x_ix_j$ ($i\ne j$). Then
$H_r(t)\circ(1+\epsilon K(t))$ satisfies all row and column ratio equations to
first order in $\epsilon$, identically in $t$, for the version of $H_r(t)$ in
which $A\times A$ and $D\times D$ are $-rtE$ and $-r^2t^{-1}E$.
\end{lemma}

\begin{proof}
Let $Q=H_r(t)$ in this scaling, and let $*$ act on coefficients by
$r\mapsto r^2$, $t\mapsto t^{-1}$, so $Q^*=Q\inv$ and $K^*=t^{-2}K$. The claim
is equivalent to $W:=(Q\circ K)Q^*=t^2(W^*)^\T$. With $T=(Q\circ K)_{GG}$,
$f=r(y+t^2\one)$ and $\xi=4x+(1+3r)t^2y$, a block computation using
$Th^*=\xi$, $T\one-f=-3rt^2\one$, $M^*f+3rt^2h^*=t^2\xi^*$, $SN^*=N$,
$J+N=-N^*$ and $SE=-E$ gives
\[
 W=\begin{pmatrix}
 C+t^2(C^*)^\T&\xi\one^\T&-3rt^2J\\
 t^2\one(\xi^*)^\T&3tE&-3rt^2N^*\\
 -3r^2J&-3r^2N&-3tE
 \end{pmatrix},\qquad C=x\one^\T+\diag x+r^2\one x^\T+2yy^\T,
\]
which satisfies $W=t^2(W^*)^\T$.
\end{proof}

Subtracting potentials and a multiple of $\sigma$ from $K$ gives a tangent
vector $Z(t)$ with integral polynomial entries, vanishing first row and column
and $Z_{33}=0$. The linear form $\ell(V)=V_{0,3}-V_{0,5}-V_{1,3}+V_{1,5}$ kills
potentials and $\sigma$, and $\ell(Z(0))=1-r$ is a unit. Let $\mathcal J(t)$
be the Jacobian of $\mathcal F$ at $U=0$. By Lemma~\ref{lem:boundary}, the
kernel of $\mathcal J(0)$ on the $35$ free coordinates is spanned by $Z(0)$.
Let $B(t)$ be the vector of second-order terms obtained by inserting $Z(t)$
(coefficients times squared differences of $Z$). Then $B(0)\notin\operatorname{im}\mathcal J(0)$, since
otherwise $\epsilon Z(0)+\epsilon^2(\ast)$ would be a second-order boundary
solution with nonzero linear term, contrary to Lemma~\ref{lem:boundary}.

\begin{proposition}[exact lift]\label{prop:lift}
$U=0$. Hence $H$ is, up to permutations and unimodular diagonal factors,
$H_r(t)$ or $(H_r(t)\inv)^\T$, with $|t|=1$ and $v(t)=c>0$.
\end{proposition}

\begin{proof}
Suppose $U\ne0$, let $\delta=\min v(U_{ij})>0$ and $V=U-\tfrac12U\circ U$, so
that the ratio equations to second order involve only differences of $V$
(truncated exponential). The lowest layer of $V$ lies in $\ker\mathcal J(0)$
and vanishes at $(3,3)$, so it is a nonzero multiple of $Z(0)$, and
$s=\ell(V)/\ell(Z(t))$ has $v(s)=\delta$. Let $R=V-sZ(t)$. If $v(R)<2\delta$,
then, as $\mathcal J(t)Z(t)=0$, the lowest layer of $R$ would lie in
$\ker\mathcal J(0)$ and be killed by $\ell$ and the $(3,3)$ coordinate, which
is impossible. So $v(R)\ge2\delta$, and in valuation $2\delta$ the equations
read $\mathcal J(t)R+\tfrac12s^2B(t)=O_{>2\delta}$; dividing by $s^2$ and
reducing contradicts $B(0)\notin\operatorname{im}\mathcal J(0)$. Finally $t$
is a cross-ratio of $H$ times a cube root of unity, so $|t|=1$.
\end{proof}

By Lemma~\ref{lem:petrescu-basic}(c), $(H_r(t)\inv)^\T$ is again of the form
$H_{r'}(t')$ after permutations and diagonal factors. This proves Theorem P.

\section{Edges with reduction \texorpdfstring{$J$}{J}: deep edges}\label{sec:D}

Items \ref{it:Dtrans}, \ref{it:DK4} of Theorem~\ref{thm:local} follow from the
next two theorems, as deep edges are $D$-edges (Lemma~\ref{lem:labels-sym})
and a $D$-$K_4$ gives a vertex with three deep neighbours.

\begin{theorem}\label{thm:Ddeep}
Every $D$-edge of a non-standard complete set of MUBs in $\C^7$ is deep.
\end{theorem}

\begin{theorem}[local four-base lemma]\label{thm:deep-local}
Let $E,B,C$ be pairwise unbiased bases of $\C^7$. If $EB$, $EC$ are deep, so is
$BC$. No basis has three deep neighbours among four pairwise unbiased bases.
\end{theorem}

\subsection{Deep edges form cliques of size at most three}

Let $V=\{z\in\kk^7: z_0=0,\ \sum_iz_i=0\}$, with the plain bilinear dot
product. On $\{z_0=0\}\cong\kk^6$, $\one\cdot\one=6\ne0$, so $V=\one^\perp$ is
non-degenerate of dimension $5$.

\begin{lemma}\label{lem:deepdata}
Let $EB$ be deep. In $E$-coordinates write the phase columns of $B$, normalized
at coordinate $0$, as $b(1+gA_j)$ with a reference column $b$, $b_0=1$,
$A_0=0$, and let $a_j=\red{A_j}$. Then $a_j\in V$, $\sum_ja_j=0$ and
$a_j\cdot a_{j'}=\delta_{jj'}+1$ for $j,j'\ne0$; in particular $a_1,\dots,a_5$
span $V$.
\end{lemma}

\begin{proof}
The dephased phase matrix $Y$ satisfies $Y(Y\inv)^\T=7I$, so the column
differences (from the reference column) and those of the inverse columns have
Gram matrix $7(I+\one\one^\T)$ on the nonzero indices. Dividing by $g$, the differences reduce to $a_j$ and $-a_j$, which
gives $a_j\cdot a_{j'}=\delta_{jj'}+1$ as $-7/g^2=1$. Row and column sums of
$(Y-J)/g$ reduce to $0$, and $I+\one\one^\T$ on six indices has rank
$5=\dim V$.
\end{proof}

\begin{proof}[Proof of Theorem~\ref{thm:deep-local}]
Let $EB$, $EC$ be deep and write the columns of $B,C$ in $E$-coordinates as
$b(1+gA_j)$, $c(1+gD_k)$ as in Lemma~\ref{lem:deepdata}, with residues
$a_j,d_k$. Let $q=c/b$ (entrywise), $q_0=1$,
$S^+_{jk}=\sum_iq_i(1+gD_{ik})/(1+gA_{ij})$ and
$S^-_{jk}=\sum_iq_i^{-1}(1+gA_{ij})/(1+gD_{ik})$. Unbiasedness of $B$ and $C$ gives $S^+_{jk}S^-_{jk}=7$. For $F_{jk}$ put
$\delta F_{jk}=F_{jk}-F_{j0}-F_{0k}+F_{00}$. Expanding gives exactly
\begin{equation}\label{eq:mixdiff}
  \widetilde{\delta S^\pm/g^2}=-a^\T\diag(\red q^{\,\pm1})\,d ,
\end{equation}
where $a,d$ have columns $a_j,d_k$. Off the zero coordinate the weighted dot
product is non-degenerate on $\kk^6$ and its restriction to $V$ has radical of
dimension $\le1$, so the right side has rank $\ge4$.

\emph{Step 1: ratio sums have valuation $\ge3$.} Scale so that
$\min v(q_i)=0$, let $t=\max v(q_i)$, $v(\theta)=t$, and use the integral
weights $q^+=q$, $q^-=\theta/q$ in place of $q^{\pm1}$, so $S^+S^-=7\theta$.
Each mixed difference $\delta S^\pm$ has rank $\ge2$ at level $g^2$: for $t=0$
by~\eqref{eq:mixdiff}; for $t>0$ the supports $I_\pm$ of $\red{q^\pm}$ are
nonempty and disjoint, moving the base coordinate outside a support $I$
multiplies each ratio sum by a unit, and then $V\to\kk^I$ is onto for
$|I|\le5$, so the rank is $|I|$ (and $\ge4$ if $|I|=6$); if one support were a
point, the ratio sums on that side would be units and those on the other side
would have valuation $\ge6+t$, whereas with the base coordinate at that point
the opposite mixed difference has nonzero rank at level $g^2$. So both
supports have $2$ to $5$ points. Now let a ratio sum on one side have
valuation $\mu<3$. Re-choosing reference columns, $F=S/S_{00}\equiv1$ on that
side (one-sided differences have valuation $\ge3$) and $v(\delta F)\ge6-\mu$,
while the other side has $v(\delta(F\inv))=\mu-t$ with rank $\ge2$ at that
level. If $\mu\le t$ this contradicts $F\inv\equiv1$; if $\mu>t$, the exact
identity
\begin{equation}\label{eq:mix-inverse}
  \delta(F\inv)_{jk}=
  \frac{(2+l_j+r_k+\mathcal E_{jk})\,l_jr_k-\mathcal E_{jk}}{(1+l_j)(1+r_k)(1+l_j+r_k+\mathcal E_{jk})},
  \quad l_j=F_{j0}-1,\ r_k=F_{0k}-1,\ \mathcal E=\delta F,
\end{equation}
shows that at this level $\delta(F\inv)$ is the leading part of $2l_jr_k$, of
rank $\le1$. So all ratio sums have valuation $\ge3$, hence exactly $3$ if
$t=0$.

\emph{Step 2: $t=0$.} Otherwise, as $v(S^+S^-)=6+t$, the residues of $S^+/g$
and $S^-/g$ are additive matrices $e+u_j+w_k$ and $f+u'_j+w'_k$ with vanishing
entrywise product, where $u,w,u',w'$ are dot products of the reduced weights
with the $a_j$, $d_k$. As each support and its complement have at least two
points, the reduced weights are not in $V^\perp=\spn(\one,e_0)$, so
$u,w,u',w'$ are non-constant with zero sum and take at least three values. If
two points $(u_j,u'_j)$ differ in both coordinates, all $(w_k,w'_k)$ lie at the
two crossing points and $w$ takes at most two values; otherwise all points
$(u_j,u'_j)$ share a coordinate. Both are impossible.

\emph{Step 3: $\red q=\one$.} Reducing $S^+/g$ gives a nowhere-zero matrix
$L_{jk}=\epsilon+u_j+w_k$ with $\epsilon=\widetilde{S^+_{00}/g}$,
$u_j=-\red q\cdot a_j$, $w_k=\red q\cdot d_k$, and the residue $-1/L$ of
$S^-/g$ must also be additive. The mixed difference of $1/L$ gives
$(u_j-u_{j'})(w_k-w_{k'})(2\epsilon+u_j+u_{j'}+w_k+w_{k'})=0$. If $u,w$ were
both non-constant, any two distinct values of $u$ would have a fixed sum, so
$u$ would take two values, impossible for seven values with zero sum. So $u$ or $w$ is constant, $\red q\in V^\perp$, and $q_0=1$,
$v(\sum q_i)=3$ give $\red q=\one$.

\emph{Step 4: signs and the half-depth bound.} Now $F\equiv1$ and $C=a^\T d$
has rank $5$. With $\epsilon'=\widetilde{S^-_{00}/g}$ we have
$\epsilon\epsilon'=-1$, $\widetilde{\delta F/g}=-C/\epsilon$ and
$\widetilde{\delta(F\inv)/g}=-C/\epsilon'$. By~\eqref{eq:mix-inverse},
$v(l_jr_k)\ge3$ and the sum of the two matrices is the residue of
$2l_jr_k/g$, of rank $\le1$. As $\rank C>1$,
\begin{equation}\label{eq:eps}
  \epsilon'=-\epsilon,\qquad\epsilon^2=1,\qquad v(l_jr_k)>3\ \text{for all }j,k.
\end{equation}
We claim $v(q_i-1)>3/2$. Otherwise let $h=\min v(q_i-1)\le3/2$,
$v(\lambda)=h$ and $z=\widetilde{(q-1)/\lambda}$, so $0\ne z\in V$. Splitting
$q=1+(q-1)$ in the one-sided differences (the constant part contributes $0$ or
$-7$) gives $\widetilde{l_j/\lambda}=-a_j\cdot z/\epsilon$ and
$\widetilde{r_k/\lambda}=d_k\cdot z/\epsilon$. As both families span the
non-degenerate $V$, some $j,k$ give $v(l_jr_k)=2h\le3$,
contradicting~\eqref{eq:eps}.

\emph{Step 5: transitivity.} The dephased matrix of $BC$ minus $J$ is
$(\mathcal E_{jk}-l_jr_k)/((1+l_j)(1+r_k))$; by~\eqref{eq:eps} its quotient by $g$
reduces to $-a^\T d/\epsilon$. So $BC$ is deep.

\emph{Step 6: no three deep neighbours.} If $EB$, $EC$, $ED$ are deep, choose
columns $x_1,x_2,x_3$ of $B,C,D$ with zeroth coordinate $1$ and put
$\varrho=x_2/x_1$, $s=x_3/x_2$, $\tau=x_1/x_3$. By Step 4 all three are
$\equiv1$ to depth $>3/2$, and $\varrho s\tau=1$ gives
$(\varrho-1)(s-1)(\tau-1)=\varrho+s+\tau-\varrho^{-1}-s^{-1}-\tau^{-1}$
coordinatewise. Sum over the coordinates and divide by $g$: the left side
reduces to $0$, and by~\eqref{eq:eps} the right side to a sum of three terms
$\pm2$, which is $\pm2$ or $\pm6\ne0$.
\end{proof}

\subsection{The first layer of a non-deep \texorpdfstring{$D$}{D}-edge}

Let $H$ be a \emph{$D$-pair}, a DCH with unit entries and $\red H=J$; let
$t=H_{i_0j_0}-1$ have minimal valuation in $H-J$, and call $\kappa=v(t)>0$ the
\emph{depth}.

\begin{lemma}[depth at most three]\label{lem:depth3}
$\kappa\le 3$. Hence a $D$-edge is deep if and only if $\kappa=3$.
\end{lemma}

\begin{proof}
Let $B_{ij}=(H_{ij}-1)/t\in\Oc$. From $\sum_jH_{ij}=7\delta_{i0}$,
$\sum_j1/H_{kj}=7\delta_{k0}$ and orthogonality,
$\sum_jB_{ij}B_{kj}/H_{kj}=(7\delta_{i0}-7\delta_{ik}-7+7\delta_{k0})/t^2$. For
$i=1$, $k=2$ the left side is integral and the right side is $-7/t^2$, so
$2\kappa\le6$.
\end{proof}

Assume now $0<\kappa<3$. The \emph{first layer} is $\red B$.

\begin{lemma}\label{lem:firstlayer}
$\red B$ is nonzero, vanishes on row and column $0$, has zero row and column sums,
satisfies $\red B\red B^\T=\red B^\T\red B=0$ and
$\sum_j(\red B_{ij}-\red B_{kj})\red B_{ij}\red B_{kj}=0$ for all $i,k$, and the
transposed identity. Consequently $\red B=xp^\T$ has rank one, and each label
$x,p\in\kk^7$ satisfies $x_0=0$, $x\ne0$, $\sum x_i=\sum x_i^2=\sum x_i^3=0$
and takes at least five distinct values.
\end{lemma}

\begin{proof}
$\sum_jB_{ij}=(7\delta_{i0}-7)/t$ with $v(7/t)>0$. The identity in the proof
of Lemma~\ref{lem:depth3} has right side of valuation $6-2\kappa>0$ and
$1/H_{kj}\equiv1$, so $\red B\red B^\T=0$. For the cubic identity, as
$B_{ij}/H_{ij}=(1-1/H_{ij})/t$, the sum
$\sum_j(B_{ij}-B_{kj})(B_{ij}/H_{ij})(B_{kj}/H_{kj})$ equals
$t^{-3}\sum_j(H_{ij}-H_{kj}-H_{ij}/H_{kj}+H_{kj}/H_{ij}+1/H_{kj}-1/H_{ij})$,
which vanishes exactly by orthogonality. Columns follow by transposition.

The row space of $\red B$ plus $\kk\one$ is totally isotropic
($\one\cdot\one=0$), so $\rank\red B\le2$. Rank two is excluded by the cubic
identities: for $\red B=xp^\T+yq^\T$ they say that two $2\times3$ contraction
matrices built from the cubic moments of $(p,q)$ and of $(x,y)$ (one with the
middle column weighted by $2$) multiply to zero. If one of them is not of full
rank, either the cubic moments vanish or a nonzero combination of the labels
takes two values, both contradicting the isotropy relations; two full-rank
such matrices cannot have zero product. So $\red B=xp^\T$ with $x_0=p_0=0$,
and zero row sums and $\red B\red B^\T=0$ give $\sum p_j=\sum p_j^2=0$. If $x$
took one nonzero value on its support, $\sum x=0$ would make the support size
divisible by $7$; so $x_i\ne x_k$ for some $i,k$ with $x_ix_k\ne0$, and the
cubic identity gives $\sum p^3=0$. If $p$ took at most three nonzero values
with multiplicities $1\le n_\nu\le6$, the Vandermonde system
$\sum_\nu n_\nu a_\nu^e=0$ ($e=1,2,3$) would force $7\mid n_\nu$. So $p$ takes
at least four nonzero values and $0$. The same holds for $x$.
\end{proof}

The next layer is described by exact identities in $\Oc$. With
$C=B\circ H\inv$, $X=B+C$, $E=B\circ C$, $G=g/t$ and
$\Delta_{ik}=\delta_{ik}+1-\delta_{i0}-\delta_{k0}$,
\begin{equation}\label{eq:XE}
  X\circ X=4E+t^2E\circ E,\quad XE^\T=EX^\T,\quad
  XX^\T=4BC^\T+t^2EE^\T,\quad BC^\T=G^2\Delta;
\end{equation}
the first follows from $B-C=tB\circ C$, the others from orthogonality, and
$\red X=2xp^\T$. Eliminating with a unit pivot, $X=NW^\T+d\,R$ with integral
columns $N,W$ lifting multiples of $x,p$, integral $R$, and $d$ a common
divisor of $t$, $G$ and the remainder such that one of $\alpha=t/d$,
$\beta=G/d$, $\red R$ is nonzero. Contracting the polarized Gram identity with
the squares of the labels gives
\begin{equation}\label{eq:quad}
  4\red\beta^2+\red\alpha^2\,\mu_4(x)\,\mu_4(p)=0,\qquad
  \mu_4(x)=\textstyle\sum_ix_i^4 .
\end{equation}

\subsection{The depth of a single pair}

Let $\omega(m)=e^{2\pi i m/7}$. A DCH $H$ is a \emph{Fourier pair} if
$H_{ij}=\omega(\pi(i)\pi'(j))$ for permutations $\pi,\pi'$ of $\F$ fixing $0$.
A Fourier pair is a $D$-pair of depth $1$, as $v(\omega(m)-1)=1$ for $m\ne0$,
and changing its reference row and column (Lemma~\ref{lem:cross}(b)) gives
again a Fourier pair. Every transition of the standard set is a Fourier pair:
the transition from the computational basis to $\mathcal B_a$ has
$H_{jk}=\omega(jk)$, and for $a\ne b$ a Gauss sum computation gives
$H_{jk}=\omega\bigl(jk/(2(b-a))\bigr)$ for the transition from $\mathcal B_a$
to $\mathcal B_b$.

\begin{proposition}\label{prop:singlepair}
Every non-deep $D$-pair has depth $1$.
\end{proposition}

\begin{proof}[Outline]
The complete proof is given in Section~S2 of the supplementary material.
Let $H$ be a non-deep $D$-pair of depth $\kappa$, so $0<\kappa<3$ by
Lemma~\ref{lem:depth3}. Starting from~\eqref{eq:XE} and~\eqref{eq:quad}, a
unit pivot gives the decomposition $X=NW^\T+dR$, and one distinguishes the
\emph{regular} case ($\red\alpha\ne0$, and then $v(d)=\kappa$) and the
\emph{early} case ($\red\alpha=0$).

(i) \emph{$\kappa\le3/2$.} A third direction gives $\kappa/2<v(d)\le\kappa$
and $4\,\widetilde{(g/t^2)}^2+\mu_4(x)\mu_4(p)=0$. For $3/2<\kappa<3$ the
third-order expansion yields moment identities $3M+\bar\rho DC=0$,
$KAB=-\bar\rho M\ne0$, $M^2=ACKBD$, whence $2M^2=0$.

(ii) \emph{The early case is empty.} A second pivot gives $R=PQ^\T+\beta Z$
with $\red Z=0$ and $\kappa+2v(d)\ge3$, so $\kappa>1$. The integral
polynomials in the labels carry perfect pairings at both ends; modulo a
small quantity the tensor $R$ splits into two hyperbolic planes, and a
calculation with Laurent expansions shows that these data are
incompatible.

(iii) \emph{The regular endpoint $\kappa=3/2$.} The labels take five
values, with two double points or one triple point. A simultaneous
permutation of rows and columns (a transposition or a $3$-cycle) fixing
the residual data lifts, over the dual numbers, to an exact symmetry of
$H$; then two columns of $H$ agree in at least four rows, which
contradicts their orthogonality (compare Theorem~\ref{thm:unitpair},
Step~5).

(iv) \emph{The regular case $\kappa<3/2$.} Both fourth moments vanish. If
$\kappa\le1$, both labels are scaled copies of $\F$ and the residual data
satisfy five scalar equations; a logarithmic-derivative identity for the
reduced kernels, which would otherwise give $-1/(B^2+1)^2=0$, excludes a
nonzero offset, and this forces $\kappa=1$ with data of the types
described below. If $1<\kappa<3/2$, then
$v(\mu_5(N))+v(\mu_5(W))=6-5\kappa$, so $5\kappa\le6$; in weighted
coordinates an alternating equation of weight $17$, together with the
orders of the coefficients, forces $5\kappa=6$ and exactly one double point
in each label, and the simultaneous transpositions of these double points
preserve $H$ exactly. Two columns of $H$ then agree in five rows, again
contradicting orthogonality. Hence $\kappa=1$.
\end{proof}

A $D$-pair of depth $1$ that is not a Fourier pair is called \emph{critical}.
At $\kappa=1$ only the regular case occurs. At each end the labels $x,p$ of
Lemma~\ref{lem:firstlayer} are nonzero multiples of the reductions of
integral labels, the nodes being these labels scaled by an element of
valuation $1/2$, and the two exact kernels of the first-layer equations
attach to $H$ residues $(b,z,K,R)\in\kk^4$ of four possible types. One
type, the \emph{Fourier candidate}, is an exact Fourier pair by local
rigidity: in integer coordinates the first non-vanishing layer of the
deviation from $\omega(ij)$ leaves one linear condition, which forces a
polynomial of degree $<7$ without constant term to have zero derivative,
hence to vanish. So a critical pair has data in
\[
  \{(0,4,2,0)\}\cup\{(b,2+2b^2,1+4b^2,0):b^4-b^2-1=0\}\cup
  \{(b,5,-1,-2):b^2=-2\},
\]
and the reversed pair has data $(-b,z,K,R)$. For the type with $b^2=-2$
an exact exchange of the two ends shows that the two weights have equal
valuation: after ten boundary unknowns are eliminated, the first difference
layer satisfies an even system with a $9\times9$ block of determinant $4b$
and an odd system with a $12\times12$ block of determinant $4$.

\subsection{A Fourier pair forces the standard set}

\begin{proposition}\label{prop:fourier}
If some transition $H^{kl}$ of a complete set $S$ is a Fourier pair, then $S$
is standard.
\end{proposition}

The proof is self-contained: Haagerup's count of cyclic $7$-roots
\cite{Haagerup1997,Haagerup2008} and the Bj\"orck--Haagerup
solutions~\cite{BjorckHaagerup2008} are replaced by an elementary bound. A
\emph{normalized cyclic $7$-root} is an $x\in(\C^\times)^7$ with $x_0=1$ and
$\sum_ix_{i+t}/x_i=0$ for $t\ne0$. With $\hat x(j)=\sum_i\omega(-ij)x_i$,
\begin{equation}\label{eq:cyclic-fourier}
  \hat x(j)\cdot\widehat{x\inv}(-j)=\textstyle\sum_t\omega(-tj)\sum_kx_{k+t}/x_k=7
  \qquad(j\in\F).
\end{equation}

\begin{lemma}[uncertainty]\label{lem:chebotarev}
If $0\ne y\in\C^7$ then $|\supp y|+|\supp\hat y|\ge8$.
\end{lemma}

This is the case $p=7$ of Chebotarev's theorem on the minors of the Fourier
matrix~\cite{Tao2005}.

\begin{lemma}[reciprocal forms]\label{lem:924}
Let $T$ be a finite set and $F_\nu,G_\nu\colon T\to\C$ ($\nu\in I$,
$|I|=14$) with $F_\nu G_\nu=1$ and $F_o=G_o=1$ for some $o\in I$. Assume that
the $F_\nu$ separate points and that each family is \emph{$7$-spanning}: a
linear functional on $\C^T$ vanishing on seven members vanishes on all. Then
$|T|\le\binom{12}{6}=924$.
\end{lemma}

\begin{proof}
\emph{Square-free reduction.} Let $B\subseteq I$, $|B|\ge d+6$. Every product
of $d$ functions $F_\nu$ lies in the span of the $F_s=\prod_{\nu\in s}F_\nu$,
$s\subseteq B$, $|s|=d$: if $\varphi$ kills these, induction on $m$ gives
$\varphi(F_{\nu_1}\cdots F_{\nu_m}F_s)=0$ for $s\subseteq B$, $m+|s|=d$. For
the step put $z=F_{\nu_2}\cdots F_{\nu_m}F_s$ and $\psi(f)=\varphi(fz)$; by
induction $\psi(F_\nu)=0$ for the at least seven $\nu\in B\setminus s$, so
$\psi(F_{\nu_1})=0$.

\emph{The space $W$.} Fix $B$ with $|B|=12$ and let $W$ be the span of the
$F_s$, $s\subseteq B$, $|s|=6$; so $\dim W\le924$, and $W$ contains all
products of six $F_\nu$, in particular $1=F_o^6$. By the reduction with $B=I$
it suffices to show $F_s\in W$ for $|s|=7$. Let $\varphi$ kill $W$, $z=F_s$
and $\psi(f)=\varphi(fz)$. For $\nu\in s$, $G_\nu z=F_{s\setminus\nu}\in W$, so
$\psi(G_\nu)=0$ for seven $\nu$, and $\varphi(z)=\psi(G_o)=0$. So $W$ contains
the constants and is closed under multiplication by every $F_\nu$; as the
$F_\nu$ separate points, multiplying by $F_\nu-F_\nu(y)$ shows that $W$
contains all indicator functions. Thus $W=\C^T$.
\end{proof}

\begin{corollary}\label{cor:924}
There are at most $924$ normalized cyclic $7$-roots.
\end{corollary}

\begin{proof}
Apply Lemma~\ref{lem:924} to a finite set $T$ of them, with the functions
$x\mapsto x_i$, $x\mapsto\hat x(j)$ and their reciprocals $x_i^{-1}$,
$\frac17\widehat{x\inv}(-j)$ (by~\eqref{eq:cyclic-fourier}). A functional
vanishing on seven $F$'s defines $y_i=\varphi(x\mapsto x_i)$ with
$\varphi(\hat x(j))=\hat y(j)$, vanishing on $a$ coordinates of $y$ and $7-a$
of $\hat y$, so $y=0$ by Lemma~\ref{lem:chebotarev}; likewise for the $G$'s.
\end{proof}

\begin{remark}\label{rem:haagerup}
Normalized cyclic $7$-roots correspond bijectively to the cyclic $7$-roots
$z\in\C^7$ in the sense of Bj\"orck (see~\cite{Haagerup2008}) via
$z_i=x_{i+1}/x_i$. The proofs of Lemma~\ref{lem:924} and
Corollary~\ref{cor:924} work verbatim with $7$ replaced by any prime $p$: if
$|I|=2p$ and both families are $p$-spanning, then
$|T|\le\binom{2p-2}{p-1}$ (in the proof take $|B|\ge d+p-1$, then
$|B|=2p-2$ and $|s|=p-1$), and Chebotarev's theorem for
$p$~\cite{Tao2005}, i.e.\ $|\supp y|+|\supp\hat y|\ge p+1$ for $0\ne
y\in\C^p$, makes the $2p$ functions $x_i$, $\hat x(j)$ and their reciprocals
$p$-spanning. Hence there are at most $\binom{2p-2}{p-1}$ cyclic $p$-roots for
every prime $p$; in particular there are finitely many. Haagerup proved
finiteness by a compactness argument based on Chebotarev's theorem
\cite[Theorem~3.5]{Haagerup2008} and showed that $\binom{2p-2}{p-1}$ is the
number of cyclic $p$-roots counted with multiplicity, using the multiplicity
theory of proper holomorphic maps~\cite{Haagerup2008}. The argument above
bounds the number of distinct solutions by linear algebra once Chebotarev's
theorem is available. The formalization covers only $p=7$.
\end{remark}

For a sequence $x$ let
$D_x(j,t)=x_{j+t}x_{j-t}/x_j^2$ and
$\mu(x)=\sum_{j,t\in\F}(D_x(j,t)+D_x(j,t)^{-1})$. Then $\mu$ is invariant under
translations $x\mapsto(x_{j+b}/x_b)_j$ and modulations
$x\mapsto(\omega(kj)x_j)_j$, and $|\mu(x)|\le98$ if all $|x_j|=1$.

\begin{lemma}[the $924$ cyclic $7$-roots]\label{lem:cyclic-list}
The normalized cyclic $7$-roots are the following $924$ distinct solutions:
\textup{(i)} $42$ chirps $\omega(ai^2+bi)$, $a\in\F^\times$, $b\in\F$, with
$\mu=0$; \textup{(ii)} $196$ Paley-type roots, the translates and modulates of
$x$ and $x(-\,\cdot\,)$, where $x_i=\alpha$ for $i\in\{1,2,4\}$, $x_i=1$
otherwise, and $2\alpha^2+3\alpha+2=0$, with $\mu=-7$; \textup{(iii)}
$294+294$ palindromic roots, the translates and modulates of six sequences
$(1,a,b,c,c,b,a)$ for each sign of $q=\pm\sqrt{21}$, determined by traces
$a+a^{-1},\dots$ satisfying explicit cubic relations involving $q$, with
$\mu=-70+14q$; \textup{(iv)} $98$ flat roots, the translates and modulates of
$(1,a,\dots,a)$ with $a+a^{-1}=-5$, with $\mu=140$. Consequently every
unimodular normalized cyclic $7$-root $x$ has $\operatorname{Re}\mu(x)<0$, or
$\mu(x)=0$ and $x$ is a chirp with $a\ne0$.
\end{lemma}

\begin{proof}
Each family consists of cyclic $7$-roots with the stated $\mu$, and the $924$
sequences are pairwise distinct; the cubic equations of family (iii) are solved
in $\C$. By Corollary~\ref{cor:924} there are no others. For unimodular $x$,
$\mu=140$ is excluded by $|\mu|\le98$, and $-7$, $-70\pm14\sqrt{21}$ are
negative.
\end{proof}

\begin{proof}[Proof of Proposition~\ref{prop:fourier}]
Applying a unitary, permuting and rephasing, we may assume that basis $k$ is
the computational basis and basis $l$ is
$(\omega(ij)/\sqrt7)_{i,j}$. For a vector $\varphi$ of one of the other six
bases put $x_i=\varphi_i/\varphi_0$; then $|x_i|=1$ and
$|\hat x(j)|^2=\hat x(j)\widehat{x\inv}(-j)=7$ for all $j$, and inverting the
Fourier transform shows that $x$ is a normalized cyclic $7$-root.

\emph{Design identity.} Let $X$ be the $49\times49$ matrix with rows indexed by
pairs $(i,l)$, columns by the $49$ normalized rays of the seven bases other
than the computational one, and entries $x(i)/x(l)$. For rays $\varphi,\psi$,
$\sum_{i,l}\frac{x(i)}{x(l)}\overline{\frac{y(i)}{y(l)}}=
49|\langle\varphi,\psi\rangle|^2\in\{49,0,7\}$ (equal, orthogonal, unbiased),
and for $i\ne l$ the sum of $x(i)/x(l)$ over one basis is
$7\sum_k\varphi_k(i)\overline{\varphi_k(l)}=0$. Hence
$(XX^*X)_{(i,l),\cdot}=49X_{(i,l),\cdot}$ for $i\ne l$, and
$(XX^*)_{(i,l),(i,l)}=49$, so $Y=XX^*$ satisfies
$\sum_s|Y_{(i,l),s}|^2=(Y^2)_{(i,l),(i,l)}=49^2=|Y_{(i,l),(i,l)}|^2$, i.e.\
the off-diagonal entries of the row $(i,l)$ vanish. For $t\ne0$ the entry
$Y_{(j+t,j),(j,j-t)}$ is $\sum_{\text{rays}}D_x(j,t)$. Therefore
$\sum_{\text{rays}}\mu(x)=\sum_j\sum_{\text{rays}}(D_x(j,0)+D_x(j,0)^{-1})
=7\cdot49\cdot2=686$. The seven Fourier rays have $D\equiv1$, $\mu=98$, and contribute $686$,
so the other $42$ rays have $\sum\mu=0$. By Lemma~\ref{lem:cyclic-list} all of
them are chirps $\omega(ai^2+bi)$ with $a\ne0$.

\emph{Slopes.} For chirps with slopes $a\ne a'$ the Gauss sum gives
$|\sum_ix_i/y_i|^2=7$, and for $a=a'$ the value is $0$ or $49$. So orthogonal
rays have equal slopes and distinct linear coefficients, and rays in different
bases have different slopes. Hence the six bases carry the six slopes in
$\F^\times$ bijectively, with $b$ running over $\F$ in each basis: the standard
set.
\end{proof}

\subsection{Critical edges in a complete set}

\begin{proposition}\label{prop:critical}
If a complete set $S$ has a non-deep $D$-edge, then some $D$-edge of $S$ is a
Fourier pair.
\end{proposition}

\begin{proof}[Outline]
The complete proof is given in Section~S3 of the supplementary material.
By Proposition~\ref{prop:singlepair} every non-deep $D$-edge of $S$ has depth
$1$. Suppose that none of them is a Fourier pair, so that all of them are
critical, and let $ol$ be one. In common coordinates of a critical pair all
rays of the other bases lie in two integral lattices defined with an element
of valuation $1/2$, so all edges at both ends are $D$-edges, and the design
moments (as in the proof of Proposition~\ref{prop:fourier}) give a tally at
$o$: a critical edge $om$ with data $(b_m,z_m,K_m,R_m)$ contributes
$\lambda_m=-(b_m^2-2)/K_m$ and $\lambda'_m=-(2+b_m^2-2(z_m+R_m))/K_m$, a deep
edge contributes $(0,0)$, and $\sum_m\lambda_m=\sum_m\lambda'_m=0$. The triple
$(b^2,\lambda,\lambda')$ of a critical edge lies on
$\{(0,1,3)\}\cup\{(u,4u,4+3u):u^2-u-1=0\}\cup\{(-2,3,1)\}$, where
$3\lambda-4\lambda'=-2$; summing over the $n$ critical edges at $o$ gives
$2n=0$ in $\kk$, so $n=7$ and every edge at $o$ is critical. Moreover
$(\lambda-2)^4=1$, so $\lambda_m=2+\zeta_m$ with $\zeta_m^4=1$; as $1$ and a
square root of $-1$ are linearly independent over $\F$, $\sum_m\zeta_m=0$
forces the seven $\zeta_m$ to be equal, and since $\lambda$ determines the
type, all edges at $o$ have one type and one value of $b^2$. A third design
functional gives $\sum_mz_mb_m/K_m=0$, hence $\sum_mb_m=0$; if $b\ne0$, then
$(2n-7)b=0$ for $n$ positive signs makes all $b_m$ equal. Reversal changes $b$
to $-b$. As every vertex now has only critical edges, all edges are
critical; on a triangle the orientations force $b=0$, so it has type
$(0,4,2,0)$ (in particular the types with $b\ne0$ are excluded by this sign
argument alone), and this type is excluded by comparing the coefficients of
degree five of the kernels at its vertices.
\end{proof}

\begin{proof}[Proof of Theorem~\ref{thm:Ddeep}]
Let $S$ be non-standard. By Proposition~\ref{prop:fourier} no $D$-edge of $S$
is a Fourier pair, so by Proposition~\ref{prop:critical} every $D$-edge of
$S$ is deep.
\end{proof}

\section{Unit edges}\label{sec:U}

\subsection{The residual ranks of a unit pair}

\begin{theorem}\label{thm:unitpair}
Let $H$ be a DCH with unit entries and $M=\red H\ne J$. Then
$\{\rank M,\rank M\inv\}=\{3,4\}$, and the rows of $M$ are pairwise
non-proportional, as are the columns. In the one of $M,M\inv$ of rank three
any four rows span the row space, and in the one of rank four any three rows
are independent; the same holds for columns.
\end{theorem}

\begin{proof}
\emph{Step 1: ranks.} Let $a=\rank M$, $b=\rank M\inv$, and $m,n$ the numbers
of projectively distinct rows and columns. By Lemma~\ref{lem:reshad},
$M(M\inv)^\T=(M\inv)^\T M=0$, and $a,b\ge2$ as $M\ne J$. If $x_1,\dots,x_n$
represent the column directions, with multiplicities $d_\nu\in\{1,\dots,6\}$,
and $y_\nu=x_\nu\inv$, then $\sum_\nu d_\nu\,x_\nu y_\nu^\T=0$ (as
$(\lambda x)\inv=\lambda^{-1}x\inv$), and as $\diag(d_\nu)$ is invertible, $a+b\le n$. By transposition,
\begin{equation}\label{eq:ab}
  a+b\le\min(m,n)\le7.
\end{equation}
Suppose $a=2$. The row space is spanned by $\one$ (row $0$) and a row $z$, so
row $i$ is $L_i(z)=\alpha_i\one+\beta_iz$ with non-proportional forms $L_i$
for the $m$ row directions, and $n$ is the number of values of $z$. Take
$q=\min(m,n)$ rows including row $0$ and $q$ distinct nodes. The inverse rows
$1/L_i(z)$ are independent on these nodes: multiplying $\sum_ic_i/L_i(z)=0$ by
$\prod_iL_i(z)$ gives a polynomial of degree $\le q-1$ with $q$ roots, and
evaluating at the roots of the non-constant $L_i$ kills all $c_i$. So $b\ge
q\ge a+b$; by symmetry also $b\ne2$. Thus $\{a,b\}=\{3,4\}$, and then $m=n=7$
by~\eqref{eq:ab}, or $a=b=3$.

\emph{Local version.} For non-proportional columns $c,c'$, $\zeta=c/c'$ takes
at least four values: $\sum\zeta=\sum\zeta^{-1}=0=\sum1$, and three values
with multiplicities $1\le n_\nu\le6$ would force $7\mid n_\nu$
(Vandermonde). Hence if $q\le4$ distinct column directions lie in a plane,
their inverse columns have rank $q$. The same holds for rows.

\emph{Step 2: a polynomial obstruction.} Let $A=\kk[T]/(P)$, $P$ monic of
degree $7$, and $X_i,Y_i\in A$ ($1\le i\le7$) with
\begin{equation}\label{eq:tensor}
  X_iY_i=1,\qquad\textstyle\sum_iX_i\otimes Y_i=0\ \text{ in }A\otimes_\kk A,
\end{equation}
the $X_i$ having at least four projective directions. Then there are no units
$w,w'\in A$ with $X_i=wf_i(T)$, $Y_i=w'g_i(T)$, $\deg f_i\le2$, $\deg g_i\le3$.
Indeed, the $f_ig_i\equiv(ww')^{-1}$ have degree $\le5$, so they equal one
nonzero polynomial $F$, and cancelling $w\otimes w'$, \eqref{eq:tensor} becomes
$\sum_if_i(s)g_i(t)=0$ (degrees below $7$). Differentiating in $s$, setting
$s=t$ and dividing by $F$ gives $(\prod_if_i)'=0$, so $\prod_if_i$ is a
polynomial in $s^7$ of degree $\le14$. Homogenized, it is
$a_0Y^{14}+a_1X^7Y^7+a_2X^{14}=Q(X,Y)^7$ with $Q=\ell_1\ell_2$ ($\kk$ is
perfect), so each homogenized $f_i$ is a multiple of $\ell_1^2$,
$\ell_1\ell_2$ or $\ell_2^2$, and the $X_i$ have at most three directions.

\emph{Step 3: the case $a=b=3$.} Let $L,L'$ be the column spaces of $M,M\inv$,
$p_\nu=x_\nu\otimes y_\nu\in L\otimes L'$, and $q_i\in(L\otimes L')^*$ the
tensor product of the $i$-th coordinate functionals, so that $q_i(p_\nu)=1$
for all $i,\nu$. Any five distinct $p_\nu$ are independent: in a relation with exactly
$h\le5$ nonzero coefficients the ranks of the corresponding $x_\nu$ and
$y_\nu$ add up to at most $h$, which is absurd for $h=1$; otherwise both are
$\ge2$, and if one is $2$ the other is $\ge\min(h,4)$ by the local version.
By transposition distinct $q_i$ are $5$-wise independent. As
$q_i(p_\nu)=1$, the $q_i-q_1$ annihilate $\spn(p_\nu)$ and span a subspace of codimension $\le1$ in
$\spn(q_i)$; as both spans have dimension $\ge5$ and $\dim L\otimes L'=9$,
both have dimension $5$ and
\begin{equation}\label{eq:spanp}
  \spn(p_\nu)=\textstyle\bigcap_i\ker(q_i-q_1).
\end{equation}
Suppose $n=6$. A \emph{tangent} at the direction $x_1$ is a pair $u\in L$,
$u'\in L'$ with $u_i(y_1)_i+(x_1)_iu'_i=0$ for all $i$ (so $x_1+\epsilon u$,
$y_1+\epsilon u'$ stay entrywise inverse modulo $\epsilon^2$), \emph{nontrivial}
if $u\notin\kk x_1$. By~\eqref{eq:spanp}, $u\otimes y_1+x_1\otimes
u'\in\spn(p_\nu)$.

\emph{Step 4: neither seven column directions nor six with a nontrivial
tangent.} Otherwise let $A=\kk^7$, respectively
$A=\kk[\epsilon]/(\epsilon^2)\times\kk^5$ with the tangent on the first factor,
and let $X_i,Y_i\in A$ be the coordinate functions of the $i$-th row of the
column table and of its inverse. They are units, satisfy~\eqref{eq:tensor}
(all values and first-order coefficients lie in $L$, $L'$, and $L\perp L'$),
and the $X_i$ have $m\ge6$ directions. The spans $U,V\subseteq A$ of the $X_i$
and of the $Y_i$ have dimension $3$, and the span $UV$ of the products is given
by the $p_\nu$ and the tangent tensor, so $\dim UV=5$. We construct
functionals $\mu,\lambda$ killing $UV$ such that $(a,b)\mapsto\mu(ab)$ is
non-degenerate and the $T$ with $\lambda(a)=\mu(Ta)$ generates $A$.

\emph{Seven points.} The annihilator of $UV$ is two-dimensional and contains
the multiplicity relation, with all coefficients nonzero; take it as $\mu$ and
a second relation as $\lambda$. The ratios $\lambda_\nu/\mu_\nu$ are distinct,
since otherwise a combination would involve at most five $p_\nu$; so
$T=(\lambda_\nu/\mu_\nu)$ generates $A$.

\emph{One double point.} Let $\lambda$ be the multiplicity relation of the six
values (it does not involve the $\epsilon$-coefficient) and $\mu$ a relation
with $\mu_\epsilon\ne0$; adding a multiple of $\lambda$, its five single-point
coefficients are nonzero. The pairing is non-degenerate, as on the double
point its Gram matrix
$\begin{psmallmatrix}\mu_0&\mu_\epsilon\\ \mu_\epsilon&0\end{psmallmatrix}$ has
determinant $-\mu_\epsilon^2$. If two single points had equal
$\mu_\nu/\lambda_\nu$, subtracting a multiple of $\lambda$ would kill both
coefficients, and restricting to the double point and the $q\le3$ single
points with nonzero coefficients would give a non-degenerate pairing on an
algebra of length $2+q$ with orthogonal projections of $U$ and $V$, whose
dimensions add up to more than $2+q$: at least $4$ for $q=0$ (the tangent is
nontrivial on both sides), $4$ for $q=1$, $5$ for $q=2$ (three distinct
directions are not collinear on both sides), and $6$ for $q=3$ (four collinear
directions have inverse rank $4>3$). So the five values
$\lambda_\nu/\mu_\nu$ are distinct and nonzero, and at the double point
$T=(\lambda_1/\mu_\epsilon)\epsilon$ with $\lambda_1\ne0$; so $T$ has minimal
polynomial $s^2\prod_{\nu=2}^6(s-\lambda_\nu/\mu_\nu)$ of degree $7$.

\emph{The common contradiction.} Now $A=\kk[T]/(P)$, $\deg P=7$, and
$U+TU\subseteq V^{\perp_\mu}$, of dimension $4$. $U$ contains no nonzero
$T$-stable subspace (else $As\subseteq U$ for some $s\ne0$, and
$\mu(AsY_1)=0$ with $Y_1$ a unit). So $T$ induces a map $U\to A/U$ of rank one
with two-dimensional kernel $W'$, and $W'\to U/W'$, $w\mapsto Tw$, has a nonzero
kernel vector $w$. Then $w,Tw,T^2w\in U$ are independent (a relation would
give a $T$-stable subspace), so $U=w\langle1,T,T^2\rangle$ with $w$ a unit as
$\one\in U$. Symmetrically $V=w'\langle1,T,T^2\rangle$, contradicting Step 2.
So for $a=b=3$ there are exactly six column directions and no nontrivial
tangent, and likewise for rows.

\emph{Step 5: simultaneous exchange.} Still $a=b=3$, so exactly one pair of
rows $i_1,i_2$ and one pair of columns $j_1,j_2$ are repeated. Re-dephase at a
non-repeated row and column, so that the repeated directions are equal. Let
$e=e_{j_1}-e_{j_2}$, divide all rows entrywise by $m_0=M_{i_1}$, and let $U_0$, $V_0$ be
the spans of the resulting rows and of their inverses. Both contain $\one$ and
lie in $e^\perp$, and $U_0\perp V_0$. If $d\in U_0\cap V_0$, then
$(\one+\epsilon d,\one-\epsilon d)$ is a tangent for $M^\T$, so $d$ is constant
by Step 4. Hence
\begin{equation}\label{eq:perp6}
  \dim(U_0+V_0)=5,\qquad(U_0+V_0)^\perp=\spn(\one,e).
\end{equation}
Let $H'$ be $H$ with the rows $i_1,i_2$ and the columns $j_1,j_2$ exchanged. If
$H'=H$, the columns $j_1,j_2$ of $H$ agree in the five rows outside $\{i_1,i_2\}$,
and column orthogonality would need two unimodular numbers summing to $-5$.
Otherwise let $v(\eta)=\min v(H'_{ij}/H_{ij}-1)>0$ and
$\Delta=\red{(H'/H-1)/\eta}\ne0$. As the exchange is an involution, $\Delta$ changes sign
under it, so $w=\Delta_{i_1}-\Delta_{i_2}$ is invariant under $j_1\leftrightarrow j_2$, and
$w_0=0$. Subtracting the row-ratio sums of $H$ and $H'$ for rows $i_1,l$,
dividing by $\eta$ and reducing gives
$\langle m_0/M_l,\Delta_{i_1}-\Delta_l\rangle=\langle M_l/m_0,\Delta_{i_1}-\Delta_l\rangle=0$. For
$l\notin\{i_1,i_2\}$, subtracting the same identities for $i_2$ gives
$w\perp M_l/m_0\in U_0$ and $w\perp m_0/M_l\in V_0$; for $l=i_2$,
$w\perp\one$. By~\eqref{eq:perp6} $w\in\spn(\one,e)$, so $w=0$. By
transposition the columns $j_1,j_2$ of $\Delta$ coincide too, so $\Delta$ is invariant under
the exchange and $\Delta=-\Delta=0$.

\emph{Step 6: projection bounds.} Let $a=3$, $b=4$ (replacing $M$ by $M\inv$
if necessary) and suppose four rows of $M$ lie in a plane. Using one of them
for column scaling and calling another $z$, they are the values at $(z,1)$ of
four non-proportional linear forms, one constant; let $\Lambda(t)$ be the product of
the three non-constant affine forms. By the local version the four inverse
rows are independent, hence span the inverse row space; their values are
functions of $z_j$, so the $z_j$ are distinct, and the inverse row space is
$\{(g(z_j)/\Lambda(z_j))_j:\deg g\le3\}$. With $P(t)=\prod_j(t-z_j)$, Lagrange
interpolation ($\sum_jf(z_j)g(z_j)/P'(z_j)=0$ for $\deg fg\le5$) shows that the
row space is $\{(\Lambda(z_j)f(z_j)/P'(z_j))_j:\deg f\le2\}$, which in
$\kk[t]/(P)$ is excluded by Step 2. So any four rows of the rank-three matrix
span. If $U,V$ are the two column spaces, $V=U^\perp$, and for a set $I$ of
coordinates $\dim V|_I=|I|-3+\dim U|_{I^c}$, so any three rows of the
rank-four matrix are independent. Columns follow by transposition.
\end{proof}

\begin{corollary}\label{cor:unitpair}
In the situation of Theorem~\ref{thm:unitpair}:
\textup{(a)} every $3\times3$ submatrix of $M$ and of $M\inv$ has rank $\ge2$;
\textup{(b)} a nonzero vector in the column space of the rank-three
(rank-four) matrix has at least four (three) nonzero entries, and within a
prescribed support of size at most five (four) the vectors of the left kernel
of the rank-four (rank-three) matrix form a space of dimension at most one;
\textup{(c)} $v(\det H)=6(7-\rank M)\in\{18,24\}$.
\end{corollary}

\begin{proof}
(a) For a full-rank factorization of the rank-four matrix, both factors
restricted to three rows (columns) have rank three, so the product has rank
$\ge3+3-4=2$; and a rank-one matrix with nonzero entries stays rank one under
entrywise inversion. (b) follows from the dimension formula in Step 6. (c)
Since $(H\inv)^\T=7H^{-1}$, the elementary divisors $s_\nu$ of $H$ over $\Oc$
satisfy $0\le s_\nu\le6$; $\rank M$ of them are $0$ and $\rank M\inv=7-\rank M$
are $6$.
\end{proof}

\subsection{No triangle of unit edges}

\begin{theorem}\label{thm:Utriangle}
For pairwise unbiased bases $A,B,C$ of $\C^7$, the edges $AB$, $BC$, $CA$ are
not all of type $U$.
\end{theorem}

\begin{proof}
Suppose they are. For each ordered pair $(E,E')$ among $(A,B)$, $(B,C)$,
$(C,A)$ let $U_{EE'}=g\,E^*E'$ (Lemma~\ref{lem:triangle-gram}) and
$M=E^*E'$, and write $U_{EE'}(i,j)=\alpha^{EE'}_i\beta^{EE'}_jc^{EE'}_{ij}$ with
$c^{EE'}=H^{EE'}$, $\alpha_i^{EE'}=gM_{i0}/M_{00}$, $\beta^{EE'}_j=M_{0j}$. Then
$T_{ijk}=x_iy_jz_k\,c^{AB}_{ij}c^{BC}_{jk}c^{CA}_{ki}$ with
$x_i=\alpha^{AB}_i\beta^{CA}_i$, $y_j=\beta^{AB}_j\alpha^{BC}_j$,
$z_k=\beta^{BC}_k\alpha^{CA}_k$, so $h_{ijk}=v(T_{ijk})=X_i+Y_j+Z_k$ with
$X=v(x)$, $Y=v(y)$, $Z=v(z)$. Let $R_{EE'}=\red{c^{EE'}}$. Recall that the sums of
$T$ over one index are $-g$; reversing the orientation replaces $T$ by $-1/T$
and $h$ by $-h$, with the same sums.

\emph{Non-constant case.} Suppose $X$ is not constant; reversing if necessary,
$I=\arg\min X$ has $s\le3$ elements. As $v(-g)=3$, $\min X+Y_j+Z_k\le3$ for
all $j,k$. Let $L$ be $R_{CA}$ restricted to the columns $I$ (scaled by $\ac(x_i)$) and
$L'$ be $R_{AB}$ restricted to the rows $I$. By the lowest layer of
$\sum_iT_{ijk}=-g$, $(LL')_{kj}\ne0$ exactly when equality holds here.
If $LL'=0$, then $\rank L+\rank L'\le s$; but both ranks are $1$ for $s=1$ and
$\ge2$ for $s\ge2$, as the rows and columns of $R_{AB}$, $R_{CA}$ are pairwise
non-proportional (Theorem~\ref{thm:unitpair}). So $LL'\ne0$ and
\begin{equation}\label{eq:supportLM}
  \min X+\max Y+\max Z=3,\qquad\supp(LL')=\arg\max Z\times\arg\max Y .
\end{equation}
If $Y$ were constant, summing over $j$ in both orientations would give
$|h_{ijk}|\le3$, whereas $X_i>\min X$ with $j,k$ as in~\eqref{eq:supportLM}
gives $h_{ijk}>3$; likewise for $Z$. So $X,Y,Z$ are non-constant, $LL'$ has
zero rows and columns while $L,L'$ have nonzero entries, both ranks are less
than $s$, and so $s=3$ and both ranks are $2$. Applied to every variable and
both orientations, every extremal layer of $X,Y,Z$ has at least three points.
Now the at least three columns of $L'$ outside $\arg\max Y$ (e.g.\ in
$\arg\min Y$) lie in the line $\ker L$, giving a rank-one $3\times3$ submatrix
of $R_{AB}$, contrary to Corollary~\ref{cor:unitpair}(a).

\emph{Constant case.} Now $h\equiv K$. From $U_{AB}U_{BC}U_{CA}=g^3I$ and
Corollary~\ref{cor:unitpair}(c), $7K=63-d_{AB}-d_{BC}-d_{CA}$ with
$d_{EE'}=v(\det H^{EE'})\in\{18,24\}$, so $|K|\le9/7$. In $A$-coordinates,
$v(U_{AB}(i,j))-v(U_{AC}(i,k))$ does not depend on $i$, so a common row scaling
and individual column scalings make all columns of $B$ and $C$ unit vectors
$\tilde b_j$, $\tilde c_k$. By $U_{CA}U_{AB}=gU_{CB}$ the pairings
$\sum_i\tilde b_j(i)/\tilde c_k(i)$ and $\sum_i\tilde c_k(i)/\tilde b_j(i)$
have valuations $3-K>0$ and $3+K>0$, and pairings within one basis are $0$ or
$7$. So the span $U_A$ of the reductions of all $\tilde b_j$, $\tilde c_k$ is
orthogonal to the span $V_A$ of their inverses, and $\dim U_A+\dim V_A\le7$.
If $\rank R_{AB}=4$, then $\dim U_A\ge4$ and $\dim V_A\ge3$, forcing
$\rank R_{AC}\inv=3$ and $\rank R_{AC}=4$. Orient each $U$-edge $E\to E'$ when
$\rank R_{EE'}=4$; as $R_{E'E}=(R_{EE'}\inv)^\T$, each edge gets exactly one
direction, and every vertex is a source or a sink, which is impossible in a
triangle.
\end{proof}

\section{Triangles with Petrescu edges}\label{sec:mixed}

By Theorem P a $P$-edge between bases $X,Y$ is
$\Delta_1\Pi_1H_r(u)\Pi_2\Delta_2$ with $v(u)>0$. Its valuation table is
$v(u)\sigma$ up to potentials, with row classes $G,A,D$, so the partition
$3+2+2$ of the vectors of $X$ (and of $Y$) is determined by the edge: $G$ is
the \emph{triple} of the edge at $X$, and $A,D$ are its \emph{pairs}. By
Lemma~\ref{lem:petrescu-basic}(c) and $H_r(u)^\T=H_r(u)$ the reversed edge is
$H_{r^2}(u^{-1})$, which after exchanging $A,D$ and reversing $G$ is
$H_{r^2}(\cdot)$ with a parameter of positive valuation.

\subsection{No \texorpdfstring{$PPU$}{PPU} triangle}

\begin{theorem}\label{thm:PPU}
Let $F,B,C$ be pairwise unbiased bases of $\C^7$. If $FB$ and $FC$ are
$P$-edges, then $BC$ is not a $U$-edge.
\end{theorem}

\begin{proof}
Suppose $BC$ is $U$, index the vectors of $F,B,C$ by $i,k,\ell$, and orient
$BC$ so that its residual matrix $R$ has rank $4$ and $R\inv$ rank $3$. The
triangle products of Lemma~\ref{lem:triangle-gram} are
$T_{ik\ell}=z_i\,b_k\,c_\ell\,H_{ik}\,M_{k\ell}\,K_{i\ell}$, where $H,K$ are
Petrescu tables (with row index $i$, by symmetry) and $M$ is the unit matrix of
$BC$ with $\red M=R$. Write $p_i(k)=v(b_kH_{ik})$, $q_i(\ell)=v(c_\ell
K_{i\ell})$ (row potentials absorbed into $z_i$), let $h_i,f_i$ be the leading
coefficient vectors of $(b_kH_{ik})_k$ and $(c_\ell K_{i\ell})_\ell$, let
$h_{i,-}$ be $h_i$ restricted to $\arg\min p_i$ and $h_{i,+}$ be $h_i\inv$
restricted to $\arg\max p_i$ (extended by zero), and define $f_{i,\pm}$
likewise with $q_i$.

\emph{Fourteen vanishing products.} Consider $h_{i,-}R$, $f_{i,+}(R\inv)^\T$,
$h_{i,+}R\inv$, $f_{i,-}R^\T$. If $h_{i,-}R\ne0$, the lowest layer of
$\sum_kT_{ik\ell}=-g$ gives $v(z_i)+\min p_i+q_i(\ell)\le3$ for all $\ell$,
with equality exactly where $(h_{i,-}R)_\ell\ne0$; hence
\begin{equation}\label{eq:ppu4}
  v(z_i)+\min p_i+\max q_i=3,\qquad h_{i,-}R\ \text{is a nonzero multiple of }f_{i,+}.
\end{equation}
If also $f_{i,+}(R\inv)^\T\ne0$, the same computation with
$\sum_\ell T_{ik\ell}^{-1}=g$ gives $v(z_i)+\min p_i+\max q_i=-3$. So for each
$i$ one of the first two products vanishes, and likewise one of the last two
(with $h_{i,+}R\inv\propto f_{i,-}$ analogous to~\eqref{eq:ppu4}): at least
$14$ vanishing products, also when $p_i$ or $q_i$ is constant.

\emph{Facts used.} The column spaces $U,V$ of $R,R\inv$ have dimensions $4,3$
and $V=U^\perp$. By Corollary~\ref{cor:unitpair}(b), nonzero vectors of $V$
($U$) have support $\ge4$ ($\ge3$), and within a prescribed support of size
$\le5$ ($\le4$) the vectors of $V$ ($U$) form a space of dimension $\le1$. Now
$h_{i,-}R=0$ means $h_{i,-}\in V$ and $h_{i,+}R\inv=0$ means $h_{i,+}\in U$; a
nonzero output in~\eqref{eq:ppu4} lies in the row space of $R$ and has support
$\ge3$, and a nonzero $h_{i,+}R\inv$ has support $\ge4$; likewise on the
$K$-side. By Lemma~\ref{lem:three-repeat}, two rows of a Petrescu table are
never proportional (in leading coefficients, on a set where their valuation
difference is constant, e.g.\ a common extremal support with proportional
extremal vectors) on four columns; two rows proportional on three columns form
$A$ or $D$, the columns being $G$; and no three rows are proportional on three
common columns.

\emph{At most six on each side.} On the $H$-side let $L_k=v(b_k)$; the $p_i$
are $L$, $L+a\mathbf 1_A$, $L-a\mathbf 1_D$ for the rows of $G,A,D$, with
$a=v(u)>0$. (i) No extremal support of $L$ is a point or lies in $A$ or $D$:
otherwise the three $G$-rows have proportional extremal vectors (the blocks
$G\times A$, $G\times D$ have rank one) with support $\le2$, which lie in
neither $V$ nor $U$, so the three products are nonzero and~\eqref{eq:ppu4}
makes three rows of $K$ proportional on at least three columns. (ii)
$\arg\max L$ does not meet $A$: otherwise the two $A$-rows have maximal support
inside $A$ with proportional vectors ($uE$ has rank one), and their outputs
make two rows of $K$ proportional on at least four columns. (iii) Hence $L$ is
not constant, $|\arg\min L|\le5$, and $|\arg\max L|\le4$ (if it were $5$, then
$\arg\max L=G\cup D$ by (ii) and $\arg\min L\subseteq A$, against (i)). In
$G$, a vanishing product of the first kind requires $h_{i,-}\in V$, and the
three rows share the support $\arg\min L$ of size $\le5$; so at most one
$G$-row qualifies, as two would be proportional on at least four columns.
Similarly at most one $G$-row has a vanishing product of the second kind, as
two rows of $G$ are never proportional on three columns. So $G$ contributes at
most two. (iv) A pair $A$ or $D$ with only one kind of
vanishing contributes at most two. If both kinds occur, its valuation function
is not constant ($L+a\mathbf1_A$ constant means $\arg\min L=A$, and
$L-a\mathbf1_D$ constant means $\arg\max L=D$, both excluded by (i)), so the
two supports are disjoint of sizes $\ge4$ and $\ge3$, hence exactly $4$ and
$3$. At most one row has a vanishing product of the first kind, and if both
had the second kind they would be proportional on the three-point maximal
support, which must then be $G$, giving $\arg\min L=A$. So each pair
contributes at most two.

So each side contributes at most $6$, in total $12<14$.
\end{proof}

\subsection{Rays across a deep edge}

Let $BC$ be a deep edge, $F$ a basis unbiased to both, and $H=\sqrt7B^*C=J+gZ$
(dephased) with $Z$ integral. For $f\in F$ the vectors $x=\sqrt7B^*f$,
$y=\sqrt7C^*f$ have unimodular entries, and $\sqrt7\,y=(H\inv)^\T x$,
$\sqrt7\,x=Hy$, $\sqrt7\,y\inv=H^\T x\inv$, $\sqrt7\,x\inv=H\inv y\inv$. The \emph{width} of $x$ is $w(x)=\max_kv(x_k)-\min_kv(x_k)$. Let $x_-$ be the
residue of $x$ divided by an element of valuation $\min v(x)$ (supported on the
lowest layer) and $x_+=(x\inv)_-$, defined up to scalars, and let
$W=\one^\perp/\kk\one$.

\begin{lemma}[deep transfer]\label{lem:deeptransfer}
\textup{(a)} $\min v(x)=\min v(y)$ and $\max v(x)=\max v(y)$, so $w(x)=w(y)$.
\textup{(b)} $\sum x_-=\sum x_+=\sum y_-=\sum y_+=0$. \textup{(c)} If
$w(x)>0$, then up to scalars $[y_-]=-\widetilde{(g/\sqrt7)}\,\red Z^\T[x_-]$ and
$[y_+]=\widetilde{(g/\sqrt7)}\,\red Z^\T[x_+]$ in $W$, and conversely. In
particular, proportionality in $W$ of the lowest (highest) vectors of rays of
positive width is the same in $B$- and in $C$-coordinates.
\end{lemma}

\begin{proof}
As $H\inv=J-gZ+O(g^2)$, if $\min v(x)<\min v(y)$, then $\sqrt7x=Jy+gZy$
forces all entries of $x$ to have the same leading term, so $w(x)=0$; then
$\min v(y\inv)<\min v(x\inv)$ and the third relation gives $w(y)=0$. So if
either width is positive the minima agree, and by inversion the maxima agree.
It remains to exclude equal zero widths with different minima. Exchanging the
ends and scaling, let $x\equiv\one$, $x_0=1$, and let all $y_k$ have the same
negative valuation. Then $S^+=\sqrt7\,y=(H\inv)^\T x$ is integral with entries
of common valuation $m\in[0,3)$, and $S^-=\sqrt7\,y\inv$ has valuation $6-m$.
Let $d=\min v(x_i-1)>0$. As $v(14)=6$, the identity
$S^+_0+S^-_0-14=\sum_i(x_i-1)^2/x_i$ gives $m\ge2d$, so $0<d<3$. The vector
$\widetilde{(x-1)/\delta}$, $v(\delta)=d$, has zero sum and vanishes at $0$, so
it is nonzero in $W$; as $\red Z$ is an isometry of $W$
(Lemma~\ref{lem:deepdata}), the differences $S^\pm_j-S^\pm_0$ both have minimal
valuation $3+d$. But $S^-_j=7/S^+_j$ makes these minimal valuations differ by
$6-2m>0$. This proves (a). For (b), when the minima agree, reduce
$\sqrt7y=(H\inv)^\T x$ divided by an element of valuation $\min v(x)$: the left
side has positive valuation and the right side reduces to $(\sum x_-)\one$. For
(c) take the next order of the same relation modulo constants.
\end{proof}

\subsection{One Petrescu table at an end of a deep edge}

Suppose moreover that $FB$ is a $P$-edge. Arrange the rays $f_i$ of $F$ as the
rows of $X=(x^{(i)}_k)$. Ignoring row scalars, $X\inv$ is a Petrescu table
$\Delta_1\Pi_1H_r(u)\Pi_2\diag(b)$ with its genuine column factor $b$. Taking an
entrywise inverse of the whole table (which exchanges low and high) we may
assume $\red r=4$ and $a=v(u)>0$. Put $U_k=v(b_k)$ with $\min U=0$. Up to row
potentials the rows of $G,A,D$ have valuations $U$, $U+a\mathbf1_A$,
$U-a\mathbf1_D$.

\begin{proposition}[column potentials]\label{prop:colpot}
Either $U=0$, or $U=s\mathbf1_G+a\mathbf1_D$ for some $s\ge0$.
\end{proposition}

\begin{proof}
The leading coefficients are those of $H_r(u)$; by
Lemma~\ref{lem:petrescu-basic}, $\red h=(4,2,1)^\T$, $M$ is invertible,
$M\one=h$, $Mh\inv=\one$, $3(M\inv)_{ij}=h_i^{-1}+h_j^{-1}$, and $N,N\inv$ are
invertible with row sums $-1$. By Lemma~\ref{lem:deeptransfer}(b) the lowest and highest
vectors of every row have zero sum. Suppose $X_0=\max U>0$. Let $l$ be the
leading vector of $b$ on $\{U=0\}$ and $n$ that of $b\inv$ on $\{U=X_0\}$,
extended by zero, and $\lambda=\sum l_A$, $\mu=\sum l_D$. The lowest and
highest sums of the $G$-rows give $l_G=-\lambda\one-\mu h\inv$,
$\sum n_G=-3\sum n_A$ and $\sum h\inv\circ n_G=-3\sum n_D$. If the lowest layer of $U$ meets $D$, the $D$-rows force both points of $D$
into it with equal coefficients, so $\mu\ne0$. If the highest layer meets $A$,
it contains $A$ with equal coefficients; then $\lambda=0$ and $n_G=0$,
contradicting $\sum n_A\ne0$. So the highest layer avoids $A$. If $\mu\ne0$,
then $D$ lies in the lowest layer and $l_G$ has at least two nonzero entries,
leaving at most one point for the highest layer, which is impossible. So the
lowest layer avoids $D$.

\emph{Case $\lambda\ne0$.} All of $G$ is in the lowest layer, so the highest
layer is $D$ and $\sum n_D=0$. Let $m=\max U_A$. If $m+a<X_0$, the highest
layer of the $A$-rows lies in $D$ and $N\inv n_D=0$, a contradiction. If
$m+a>X_0$, it lies in $A$, forcing $m=0$, $X_0<a$; then the lowest layer of the
$D$-rows is $D$ alone with equal coefficients, against $\sum n_D=0$. So
$m+a=X_0$. If $m>0$, the lowest layer of the $D$-rows consists of $G$ and one
point of $A$; the $G$-contributions of the two rows agree and the
$A$-contributions differ, against the two zero sums. Hence $m=0$, $X_0=a$:
the case $s=0$.

\emph{Case $\lambda=0$.} The lowest layer is exactly $A$, with opposite
coefficients, and $a\le X_0$ (otherwise the highest layer of the $A$-rows lies
in $A$ and needs equal coefficients). Let $d_0=\min U_D$. If $d_0>a$, the
lowest layer of the $D$-rows is $A$, against the invertibility of $N$. If
$d_0<a$, it is $D$ alone, so both points of $D$ have valuation $d_0$; the
highest layer then lies in $G$, $n_G$ is orthogonal to $\one$ and $h\inv$, so
(as $h$ has distinct entries) all of $G$ is in the highest layer, and the
lowest layer of the $A$-rows is $D$ alone, again against the invertibility of
$N$. Hence $d_0=a$. If $X_0>a$, the highest layer of the $A$-rows avoids $A$,
cannot contain exactly one point of $D$ (compare the two rows), so lies in
$G$, and as before $U_G=X_0$; adding the two $A$-rows, the $E$-part cancels
and $N$ has column sums $-1$, so both points of $D$ are at $a$: the second
form with $s=X_0$. If $X_0=a$, then $U_D=a$; if some point of $G$ lies below
$a$, the lowest layer of the $A$-rows and the highest layer of the $D$-rows
lie in $G$, so the minimum and the maximum of $U_G$ are attained twice and
$U_G$ is constant. This is again the second form.
\end{proof}

\begin{corollary}[widths and proportionality classes]\label{cor:widths}
The widths of the rows of $G,A,D$ are $0,a,a$ if $U=0$, and
$\max(s,a),|s-a|,s$ otherwise; they are never all equal. Among the rows of
positive width, the unique class of at least two rows with proportional lowest
(highest) vectors in $W$ is as follows:
\begin{center}\small
\begin{tabular}{lllll}
\toprule
column potential & rows of max.\ width & compared rows & low & high\\
\midrule
$U=0$ & $A\cup D$ & $A\cup D$ & $D$ & $A$\\
$0<s<a$ & $G$ & $A\cup D$ & $A$ & $D$\\
$s=0$ & $G\cup A$ & $G\cup A$ & $A$ & $G$\\
$s\ge a$ & $G\cup D$ & $G\cup D$ & $G$ & $D$\\
\bottomrule
\end{tabular}
\end{center}
So $G$ and the partition $\{A,D\}$ are determined by the widths and these
relations, whichever end is called low; exchanging low and high exchanges the
last two columns.
\end{corollary}

\begin{proof}
The widths follow from Proposition~\ref{prop:colpot}; equality in the second
case would need $s\ge a$ and $|s-a|=s$, i.e.\ $a=0$. The table follows from
the block form, since two rows of a pair whose support contains both columns
of $N$ or $N\inv$ are not proportional, the rows of $M$ and of $M\inv$ are
pairwise non-proportional, and two nonzero zero-sum vectors with complementary
supports are not proportional modulo constants.
\end{proof}

\begin{theorem}\label{thm:DPU}
Let $F,B,C$ be pairwise unbiased with $BC$ deep and $FB$ a $P$-edge. Then $FC$
is not a $U$-edge. Hence a non-standard complete set has no $DPU$ triangle.
\end{theorem}

\begin{proof}
If $FC$ were $U$, its table would be additive, so all rays of $F$ would have
the same width in $C$-coordinates, hence by Lemma~\ref{lem:deeptransfer}(a) in
$B$-coordinates, contradicting Corollary~\ref{cor:widths}. The second
statement follows from Theorem~\ref{thm:Ddeep}.
\end{proof}

\subsection{No \texorpdfstring{$PPD$}{PPD} triangle}

The following lemma is proved in $\C$, with its genuine conjugation.

\begin{lemma}[three-point character lemma]\label{lem:char3}
Let $Q(u)=H_r(u)$ as in~\eqref{eq:petrescu}, so
$M_{ij}=(h_i+h_j+\gamma\bar h_i\bar h_j)/3$ with $\gamma=1+3r$. For unimodular $u,u',Z_1,\dots,Z_7\in\C$, the matrix
$L=Q(u)\diag(Z)\overline{Q(u')}$ cannot have all entries of modulus $\sqrt7$;
in fact the entries with at least one index in $G$ cannot all have modulus
$\sqrt7$.
\end{lemma}

\begin{proof}
Write the parts of $Z$ as $z\one+xh+y\bar h$, $(a+p,a-p)^\T$, $(d+q,d-q)^\T$,
so $|z|^2+|x|^2+|y|^2=1$ and $|a|^2+|p|^2=|d|^2+|q|^2=1$. For $j\in G$ put
$\phi=\bar h_j$. By $M\one=h$, $M\bar h=\one$, $Mh=\gamma\bar h$, the two
$A$-rows of $L$ in column $j$ are
$z-d+y\phi+\bar\gamma x\bar\phi\pm\bigl(2up\phi+(r^2-r)q\bigr)$. Averaging the
squared moduli over the signs and over $\phi$, with $|\gamma|^2=7$,
\begin{equation}\label{eq:char1}
  |z-d|^2+|y|^2+7|x|^2=4|a|^2+3|d|^2 .
\end{equation}
Transposing $L$ exchanges the factors, fixes $Z$ and exchanges the roles of
$x,y$, so $|x|=|y|$. If $x=y=0$, $|2up\phi+(r^2-r)q|$ is constant in $\phi$, so
$pq=0$; if $p=0$, then $|a|=1$ and $4+3|d|^2>(1+|d|)^2$
contradicts~\eqref{eq:char1}; if $q=0$, the same averaging on the $D$-rows gives
$|z-a|^2=4+3|a|^2$, again impossible. So $x\ne0$. In $G\times G$ take the
three positions with $\theta=h_i$ and $\theta\bar h_j=r$. Using
$1+\gamma r+\bar\gamma\bar r=-3$ and $1+\gamma\bar r+\bar\gamma r=6$, the three
entries are $C-x\theta+2ry\bar\theta$ with $3C=z+6d+(z+6a)r+7z\bar r$. Their
squared moduli are $7$, which gives $|C|^2+5|x|^2=7$ and a vanishing linear
relation implying $|C|\,|x|\le2|x|^2$. Hence $7\le9|x|^2\le9/2$.
\end{proof}

Together with the proof of Proposition~\ref{prop:fourier} and the fact that
two unimodular numbers cannot sum to $-5$ (Proposition~\ref{prop:normalform}
and Theorem~\ref{thm:unitpair}, Step~5), this is one of the few places where
complex absolute values are used beyond the identity $\overline z=1/z$. To
apply it we use the following relabellings of Petrescu
tables, which only introduce unimodular factors: a cyclic relabelling of the
triple multiplies $h$ and $M$ by $r$, which is absorbed by multiplying $G,A$
by $\lambda$ and $D$ by $\lambda^{-1}$, $\lambda^2=r$; exchanging the points of
$A$ at one end and of $D$ at the other preserves the $N$-blocks and replaces
$u$ by $-u$; exchanging both pairs and reversing the triple, then multiplying
$G$ by $h_i$, turns $Q(u)$ into $Q(u^{-1})$, as
$M(h_i^{-1},h_j^{-1})=M(h_i,h_j)/(h_ih_j)$.

\begin{theorem}\label{thm:PPD}
Let $F,B,C$ be pairwise unbiased with $FB$ and $FC$ $P$-edges. Then $BC$ is not
deep. Hence a non-standard complete set has no $PPD$ triangle.
\end{theorem}

\begin{proof}
Suppose $BC$ is deep, with $H=\sqrt7B^*C$ dephased as above, and let $X,Y$
have rows $x^{(i)}=\sqrt7B^*f_i$, $y^{(i)}=\sqrt7C^*f_i$ ($f_i\in F$). As
$X\inv=\overline X$ and $FF^*=I$,
\begin{equation}\label{eq:XYidentity}
  (X\inv)^\T Y=7B^\T\overline F F^\T\overline C=\sqrt7\,H\inv ,
\end{equation}
and only the fact that the right side reduces to $0$ modulo $g$ is used.

\emph{Alignment.} $X\inv$ and $Y$ are, up to row scalars, Petrescu tables with
genuine column factors, so Proposition~\ref{prop:colpot} and
Corollary~\ref{cor:widths} apply, and by Lemma~\ref{lem:deeptransfer} widths
and proportionality relations agree for $X$ and $Y$. So the two tables have
the same triple $G$ at $F$ and the same unordered pair partition; the pairs
correspond as ordered pairs if both tables are normalized with the same
direction of leading relations, and $A,D$ are exchanged otherwise. Moreover
$\min v(x^{(i)})=\min v(y^{(i)})$ for every ray, by
Lemma~\ref{lem:deeptransfer}(a).

\emph{Case 1: the $3\times3$ blocks have different orientations.} After a
global inversion ($H\mapsto H\inv$) the $G\times G$ blocks of $X\inv$ and $Y$
are invertible after reduction. Let $b,b'$ be the common valuations of the
$G$-columns in the two tables and $w$ the width of the $G$-rows; the four cases
of Corollary~\ref{cor:widths} (with low and high exchanged between the tables)
give $b+b'=w$. For a $G$-row $i$ with row potentials $p_i,q_i$ in $X\inv$ and
$Y$, $\min v(x^{(i)})=\min v(y^{(i)})$ gives $p_i+q_i=-w$. So each product
contributed by the $G$-rows to the $G\times G$ block of~\eqref{eq:XYidentity}
is a unit, and their sum reduces to an invertible matrix (two invertible
$M$-blocks, up to permutation and unit scalings, with an invertible diagonal
matrix between). Each pair contributes a matrix of rank $\le1$, as both
factors have rank one on its two rows and three columns; their sum is integral
(the total minus the $G$-part) of rank $\le2$, so it cannot cancel the
invertible $G$-part modulo $\mm$, while $\sqrt7H\inv$ reduces to $0$.

\emph{Case 2: same orientation.} After a global inversion the $G\times G$
blocks of $X$ and $Y$ are invertible and $A$, $D$ correspond. The $G$-column
potentials agree ($0$ in the first type of Proposition~\ref{prop:colpot}, the
common width $s$ of the $D$-rows in the second). Restrict~\eqref{eq:XYidentity}
to the $G$-columns at both ends. The $G$-rows contribute units; after removing
the unit parts of the column factors the pairs contribute an element of
$\spn(h\inv h^\T,J)$, whose reductions are independent, so the coefficients are
integral. With $\Pi$ the relative permutation of the common triple and
$\lambda_i\ne0$ the leading coefficients of the quotients of row factors,
reduction gives
$(M\inv)^\T\diag(\lambda)\,\Pi\,M+\alpha\,h\inv h^\T+\delta J=0$. Using
$3M\inv=h\inv\one^\T+\one(h\inv)^\T$, $M\one=h$, $Mh\inv=\one$ and comparing
coefficients of $h\inv$ and $\one$, $\lambda^\T\Pi\in\kk\one^\T$ and
$(h\inv)^\T\diag(\lambda)\Pi\in\kk(h\inv)^\T$. So $\lambda$ is constant and
$\Pi$ preserves the line of $h\inv$, i.e.\ is a cyclic shift (the cube roots
of unity have distinct residues). Taking complex conjugates
of~\eqref{eq:XYidentity} and using the relabellings above (a cyclic shift makes
the relative permutation of $G$ trivial, and the pairs can be aligned point by
point), the complex matrix~\eqref{eq:XYidentity}, all of whose entries have
modulus $\sqrt7$, takes the form excluded by Lemma~\ref{lem:char3}, the two
tables carrying opposite cube roots (in the block normalization $u=-rt$, so
$u^{-1}=-r^2/t$).
\end{proof}

\subsection{Orientation of \texorpdfstring{$P$}{P}-edges}\label{sec:orient}

\begin{theorem}\label{thm:orient}
Orient a $P$-edge $XY$ from $X$ to $Y$ if in the Petrescu form of the
transition from $X$ to $Y$ the cube root satisfies $\red r=4$, i.e.\ the
reduced $3\times3$ block on $G\times G$ is invertible. Then every $P$-edge gets
exactly one orientation, and there is no triangle of $P$-edges $X\to Y$,
$Y\to Z$, $X\to Z$.
\end{theorem}

The first statement holds because $\det M=1+3r$
(Lemma~\ref{lem:petrescu-basic}), so for $\red r=2$ the block has rank two, and
reversal replaces $r$ by $r^2$. For the
second fix a transitive triangle $X\to Y\to Z$, $X\to Z$ and traverse it as
$X,Y,Z,X$; the residues of the cube roots along the traversed edges are
$4,4,2$. At $X$ and $Z$ the two incident tables have different orientations
(\emph{mixed} vertices); at $Y$ both have invertible $3\times3$ blocks (the
\emph{middle} vertex).

\subsubsection*{Product sums at a common vertex}

Fix a vertex (index $j$) and let $i,k$ index the other two bases. Let the
incident tables be $H_r(u)$ (rows $i$, columns $j$) and $H_s(u')$ (rows $\pi
j$, columns $k$) with amplitudes $c=v(u)>0$, $d=v(u')>0$, let $G_1,A_1,D_1$
and $G_2,A_2,D_2$ be their blocks at the common vertex, and put
$F_{ik}=\sum_jH_r(u)_{ij}z_jH_s(u')_{\pi j,k}$ and
$F'_{ik}=\sum_jH_r(u)_{ij}^{-1}z_j^{-1}H_s(u')_{\pi j,k}^{-1}$, where the $z_j$
are the phases stripped off at the common vertex. By the triangle identity, up
to row and column factors $F$ is the entrywise inverse of the third table, $F'$
is the third table, and
\begin{equation}\label{eq:FF7}
  F_{ik}F'_{ik}=7 .
\end{equation}
Let $\beta_j=v(z_j)$ and let $a_j,b_j$ be the blocks of $j$ in the two tables.
For $i\in P$, $k\in Q$ (blocks of the outer bases) the summands of $F_{ik}$
have valuations $m_j=\beta_j+c\,\sigma(P,a_j)+d\,\sigma(Q,b_j)$. The \emph{low
end} is the contribution of $\arg\min m$ to $F$ (leading coefficients, possibly
cancelling), the \emph{high end} that of $\arg\max m$ to $F'$. As
$\min m-\max m\le0<v(7)$, by~\eqref{eq:FF7} the two ends are not both nonzero
at one position.

The proof of Theorem~\ref{thm:orient} consists of the following four
steps. They are case analyses of the low and high ends; we state them here and
give their proofs in Section~S4 of the supplementary material.

\begin{proposition}\label{prop:sametriple}
If at some vertex the two incident tables have the same triple $G$, then the
pairs coincide in reversed order ($A_1=D_2$, $D_1=A_2$), the amplitudes are
equal, $\beta$ is constant, and on each pair the two leading coefficients of
$z$ coincide.
\end{proposition}

\begin{proposition}\label{prop:mixed}
At a mixed vertex the two triples are different.
\end{proposition}

\begin{proposition}\label{prop:middle}
If at the middle vertex the two outer vertices have different triples for
their two incident tables, then the two triples at the middle vertex differ.
\end{proposition}

By Propositions~\ref{prop:mixed} and~\ref{prop:middle} (which applies since
both mixed vertices have distinct triples), the two triples are different at
all three vertices.

\begin{proposition}\label{prop:sixth}
If all three vertices have distinct triples, then at a mixed vertex $\beta$ is
not constant, and its lowest layer is exactly $A_1=A_2$ or its highest layer
is exactly $D_1=D_2$.
\end{proposition}

\begin{proposition}\label{prop:seventh}
Suppose $G_1\ne G_2$ at a vertex and the two triples at the outer column
vertex differ. Then it is impossible that $D_1=D_2=D$ and $\arg\max\beta=D$,
and impossible that $A_1=A_2$ and $\arg\min\beta=A_1$.
\end{proposition}

\begin{proof}[Proof of Theorem~\ref{thm:orient}]
In a transitive $P$-triangle all three vertices have distinct triples
(Propositions~\ref{prop:mixed}, \ref{prop:middle}); at a mixed vertex
Proposition~\ref{prop:sixth} gives a shared pair $A_1=A_2=\arg\min\beta$ or
$D_1=D_2=\arg\max\beta$, which Proposition~\ref{prop:seventh} excludes.
\end{proof}

This completes the proof of Theorem~\ref{thm:local} and of the Main Theorem.

\section{Remarks on other prime dimensions}\label{sec:remarks}

The strategy makes sense in every prime dimension $p$: label the edges of the
complete graph on the $p+1$ bases by the reduction of the dephased transitions
at a prime above $p$, and exclude local configurations. The graph argument of
Lemmas~\ref{lem:graph1} and~\ref{lem:graph2} only needs $|V|\ge7$, so for every
prime $p\ge7$ it applies as soon as the analogues of the local statements of
Theorem~\ref{thm:local} are known. The proofs of these local statements use
$p=7$ in several essential ways.
\begin{enumerate}[label=(\arabic*)]
\item Theorem~P describes all transitions with a non-unit cross-ratio. Its
  proof is a case analysis whose arithmetic takes place in characteristic $7$
  (for instance the class sizes $3,2,2$ in
  Proposition~\ref{prop:threeclasses} and the fact that $1,2/3,3/2$ are
  distinct modulo $7$), and it uses that the cube roots of unity in Petrescu's
  matrices have residues in $\F$ (Lemma~\ref{lem:petrescu-basic}(d)).
  Petrescu's thesis~\cite{Petrescu1997} also treats other prime dimensions, so
  an analogue of Theorem~P for larger $p$ would have to account for further
  families.
\item Proposition~\ref{prop:fourier} uses the complete list of cyclic
  $7$-roots (Lemma~\ref{lem:cyclic-list}) through the sign of
  $\operatorname{Re}\mu$. The upper bound of Remark~\ref{rem:haagerup} holds
  for every prime, but for larger $p$ one would need the analogous information
  about all cyclic $p$-roots, or another argument showing that a Fourier pair
  forces the standard set.
\item The residual ranks $\{3,4\}$ of Theorem~\ref{thm:unitpair}, which drive
  Sections~\ref{sec:U} and~\ref{sec:mixed}, come from $a+b\le7$, and many
  residue computations use the arithmetic of $\F$ directly (for instance
  $4\ne0$ in Step~4 of the proof of Proposition~\ref{prop:threeclasses}).
\end{enumerate}
We do not know whether the approach extends to the next prime, $p=11$.

\section{Formal verification}\label{sec:formal}

We use Lean~4~\cite{Lean4}, toolchain
\texttt{leanprover/lean4:v4.37.0-rc2}, and Mathlib~\cite{Mathlib2020}, commit
\texttt{065b579eb34c} (pinned in \texttt{lake-manifest.json}). The
sources are available at
\url{https://github.com/OIerYangJZ/mub7-uniqueness-lean} and archived on
Zenodo~\cite{Zenodo}; line numbers refer to release v1.1.0. The $32$
files \texttt{MUB7*.lean} are built by \texttt{lake exe cache get; lake build}
without errors or \texttt{sorry}, and \texttt{\#print axioms
MUB7.mub7\_unique} in \texttt{MUB7.lean} reports only \texttt{propext},
\texttt{Classical.choice} and \texttt{Quot.sound}.

The formal statement, from \texttt{MUB7Defs.lean} (bases are unitary matrices whose columns are the
basis vectors) and \texttt{MUB7Label.lean}:

\begin{lstlisting}
def Unbiased (U V : Matrix (ZMod 7) (ZMod 7) ℂ) : Prop :=
  ∀ i j, Complex.normSq ((star U * V) i j) = 1 / 7
structure CompleteMUB where
  B : Fin 8 → Matrix (ZMod 7) (ZMod 7) ℂ
  unitary : ∀ k, B k ∈ Matrix.unitaryGroup (ZMod 7) ℂ
  unbiased : ∀ k l, k ≠ l → Unbiased (B k) (B l)
def EquivalentTo (S : CompleteMUB) (T : Fin 8 → Matrix (ZMod 7) (ZMod 7) ℂ) : Prop :=
  ∃ W ∈ Matrix.unitaryGroup (ZMod 7) ℂ, ∃ σ : Equiv.Perm (Fin 8), ∀ k,
    ∃ π : Equiv.Perm (ZMod 7), ∃ φ : ZMod 7 → ℂ, (∀ j, ‖φ j‖ = 1) ∧
      ∀ i j, (W * S.B k) i j = T (σ k) i (π j) * φ j
noncomputable abbrev ω : AddChar (ZMod 7) ℂ := ZMod.stdAddChar
noncomputable def r7 : ℝ := (Real.sqrt 7)⁻¹
noncomputable def quadBasis (a : ZMod 7) : Matrix (ZMod 7) (ZMod 7) ℂ :=
  Matrix.of fun x j => (r7 : ℂ) * ω (a * x ^ 2 + j * x)
noncomputable def stdOpt : Option (ZMod 7) → Matrix (ZMod 7) (ZMod 7) ℂ
  | none => 1
  | some a => quadBasis a
noncomputable def stdB (k : Fin 8) : Matrix (ZMod 7) (ZMod 7) ℂ :=
  stdOpt (finSuccEquiv 7 k)
def IsStandard (S : CompleteMUB) : Prop := EquivalentTo S stdB
\end{lstlisting}

Here \texttt{ZMod.stdAddChar} is $x\mapsto e^{2\pi ix/7}$, so \texttt{stdB}
lists $I$ followed by the bases~\eqref{eq:standard}, and in
\texttt{EquivalentTo} the common unitary $W$ sends vector $j$ of basis $k$ to
vector $\pi(j)$ of basis $\sigma(k)$ up to a phase. The main theorem, in
\texttt{MUB7Main.lean}, is

\begin{lstlisting}
theorem mub7_unique (S : CompleteMUB) : IsStandard S
\end{lstlisting}

The isomorphism $\iota$ (\texttt{MUB7Cp.lean}) comes from $\#\Cp=\mathfrak c$
and Mathlib's classification of algebraically closed fields; the labels are
defined via $\|\iota(H^{kl}_{ij})\|$ as in Definition~\ref{def:labels}.
Section~S5 of the supplementary material lists the Lean files and
declarations that correspond to the sections of this paper and of the
supplement.

\section*{Author contributions}

J.~Yang chose the problem and carried out most of the proof, including
computer-assisted exploration with ChatGPT. Y.~Liu found analytic proofs for a
few steps that were originally to be verified by computer, and used ChatGPT to
streamline some lengthy arguments. J.~Yang completed the Lean formalization
using Claude, ChatGPT, Gemini and DeepSeek, and Y.~Liu checked the Lean
formalization. J.~Yang and Y.~Liu wrote the manuscript. X.-H.~Deng checked the
entire manuscript and the Lean formalization and confirmed that they are
correct. Y.~Li supervised the project. All authors take responsibility for
the results.

\section*{Acknowledgments}

Yangyang Li acknowledges support from the National Natural Science
Foundation of China under Grant No.~62476209, the Key Research and
Development Program of Shaanxi under Grant No.~2024CY2-GJHX-18, and the
Fundamental Research Funds for the Central Universities under Grant
No.~QTZX26097. Xiu-Hao Deng acknowledges support from the Science, Technology
and Innovation Commission of Shenzhen Municipality (Grant
Nos.~JCYJ20170412152620376 and KYTDPT20181011104202253), the Innovation
Program for Quantum Science and Technology (Grant No.~2021ZD0301703), the
Guangdong Major Project of Basic Research (Grant No.~2025B0303000007), and
the Shenzhen Science and Technology Program (Grant
No.~KQTD20200820113010023).


\begin{thebibliography}{99}

\bibitem{BBELTZ2007}
I.~Bengtsson, W.~Bruzda, \AA.~Ericsson, J.-\AA.~Larsson, W.~Tadej and
K.~\.Zyczkowski,
\emph{Mutually unbiased bases and Hadamard matrices of order six},
J. Math. Phys. \textbf{48} (2007), 052106, \doi{10.1063/1.2716990}.

\bibitem{BN2026}
D.~Bisch and R.~Nicoara,
\emph{Invariants of subfactors associated to Petrescu's Hadamard matrices of
order $7$}, preprint (2026), \arxiv{2611.25638}.

\bibitem{BjorckHaagerup2008}
G.~Bj\"orck and U.~Haagerup,
\emph{All cyclic $p$-roots of index $3$, found by symmetry-preserving
calculations}, preprint (2008), \arxiv{0803.2506}.

\bibitem{BWB2010}
S.~Brierley, S.~Weigert and I.~Bengtsson,
\emph{All mutually unbiased bases in dimensions two to five},
Quantum Inf. Comput. \textbf{10} (2010), 803--820, \doi{10.26421/QIC10.9-10-6}.

\bibitem{CWT2026a}
M.~C\'ardenes Wuttig and J.~Tindall,
\emph{A complete classification of complex Hadamard matrices of order six},
preprint (2026), \arxiv{2608.18053}.

\bibitem{CWT2026b}
M.~C\'ardenes Wuttig and J.~Tindall,
\emph{Using topology to reveal all mutually unbiased bases in dimension six},
preprint (2026), \arxiv{2611.06917}.

\bibitem{DEBZ2010}
T.~Durt, B.-G.~Englert, I.~Bengtsson and K.~\.Zyczkowski,
\emph{On mutually unbiased bases},
Int. J. Quantum Inf. \textbf{8} (2010), 535--640, \doi{10.1142/S0219749910006502}.

\bibitem{Haagerup1997}
U.~Haagerup,
\emph{Orthogonal maximal abelian $*$-subalgebras of the $n\times n$ matrices
and cyclic $n$-roots},
in: Operator Algebras and Quantum Field Theory (Rome, 1996),
International Press, Cambridge, MA, 1997, pp.~296--322.

\bibitem{Haagerup2008}
U.~Haagerup,
\emph{Cyclic $p$-roots of prime lengths $p$ and related complex Hadamard
matrices}, preprint (2008), \arxiv{0803.2629}.

\bibitem{Ivanovic1981}
I.~D.~Ivanovi\'c,
\emph{Geometrical description of quantal state determination},
J. Phys. A: Math. Gen. \textbf{14} (1981), 3241--3245, \doi{10.1088/0305-4470/14/12/019}.

\bibitem{Jaswal2026a}
M.~Jaswal,
\emph{An independent certified computation excluding four mutually unbiased
bases in dimension six}, Zenodo preprint, version~2 (2026),
\doi{10.5281/zenodo.23533384}.

\bibitem{Jaswal2026b}
M.~Jaswal,
\emph{Triplets of mutually unbiased bases in dimension six}, Zenodo preprint
(2026), \doi{10.5281/zenodo.23991331}.

\bibitem{Lean4}
L.~de~Moura and S.~Ullrich,
\emph{The Lean 4 theorem prover and programming language},
in: Automated Deduction -- CADE 28, Lecture Notes in Comput. Sci.
\textbf{12699}, Springer, 2021, pp.~625--635, \doi{10.1007/978-3-030-79876-5_37}.

\bibitem{Mathlib2020}
The mathlib Community,
\emph{The Lean mathematical library},
in: Proceedings of the 9th ACM SIGPLAN International Conference on Certified
Programs and Proofs (CPP 2020), ACM, 2020, pp.~367--381, \doi{10.1145/3372885.3373824}.

\bibitem{MW2026}
D.~McNulty and S.~Weigert,
\emph{Mutually unbiased bases in composite dimensions -- a review},
Quantum \textbf{10} (2026), 2051, \doi{10.22331/q-2026-04-01-2051}.

\bibitem{OAIFourier}
OpenAI,
\emph{Exact Fourier certificates for complex Hadamard matrices of order six},
OpenAI Math Release preprint, dated 24 September 2026,
\url{https://github.com/openai/math/tree/main/preprints/Exact-Fourier-certificates-for-complex-Hadamard-matrices-of-order-six-September-24-2026}.

\bibitem{OAIMUB}
OpenAI,
\emph{The maximum number of mutually unbiased bases in dimension six},
OpenAI Math Release preprint, dated 24 September 2026,
\url{https://github.com/openai/math/tree/main/preprints/The-maximum-number-of-mutually-unbiased-bases-in-dimension-six-September-24-2026}.

\bibitem{Petrescu1997}
M.~Petrescu,
\emph{Existence of continuous families of complex Hadamard matrices of certain
prime dimensions and related results},
Ph.D. thesis, University of California, Los Angeles, 1997.

\bibitem{TZ2006}
W.~Tadej and K.~\.Zyczkowski,
\emph{A concise guide to complex Hadamard matrices},
Open Syst. Inf. Dyn. \textbf{13} (2006), 133--177, \doi{10.1007/s11080-006-8220-2}.

\bibitem{Tao2005}
T.~Tao,
\emph{An uncertainty principle for cyclic groups of prime order},
Math. Res. Lett. \textbf{12} (2005), 121--127, \doi{10.4310/MRL.2005.v12.n1.a11}.

\bibitem{WoottersFields1989}
W.~K.~Wootters and B.~D.~Fields,
\emph{Optimal state-determination by mutually unbiased measurements},
Ann. Physics \textbf{191} (1989), 363--381, \doi{10.1016/0003-4916(89)90322-9}.

\bibitem{YLLD2026}
J.~Yang, Y.~Liu, Y.~Li and X.-H.~Deng,
\emph{No complete set of mutually unbiased bases in $\C^6$ without Fourier
vanishing}, preprint (2026), \arxiv{2611.19809}.

\bibitem{ZK2019}
I.~Yu.~Zhdanovskiy and A.~S.~Kocherova,
\emph{Algebras of projectors and mutually unbiased bases in dimension $7$},
J. Math. Sci. \textbf{241} (2019), 125--157, \doi{10.1007/s10958-019-04413-8}.

\bibitem{Zenodo}
\emph{Lean~4 formalization of the uniqueness of complete MUBs in dimension~7},
software, release v1.1.0, Zenodo, 2026, \doi{10.5281/zenodo.25189207}.

\end{thebibliography}
\end{document}